# Active 3D Visuomotor Problem-Solving: Block-Copying Revisited

Markus D. Solbach, Mohit Goyal, Sakar Khattar, Jayant Varma,

Bjorn Vlaskamp, Konstantine Tsotsos, John K. Tsotsos

## Abstract

Although humans and now machines (let alone many animals) can perform interesting and useful visual tasks using single images as the only input, the full breadth of human visual intelligence depends on our dynamic connection with the physical world around us. We both visually probe our 3D world and manipulate its spatial geometry depending on how we seek to achieve our goals. This study, extending the seminal work of the Ballard-Hayhoe lab and collaborators, investigates human visual problem-solving for a 3D block copying task in both static and dynamic settings. Subjects were required to create an identical copy of a magnetic block model. Building blocks were provided, untethered subjects were free to move around the test apparatus as they wished, and all eye and head movements were recorded as were both hands. The platform supporting the model and blocks could be static or rotated at variable speeds. Analyzing performance, oculomotor metrics, and kinematics reveals that some past findings are confirmed, others have contrary evidence, and several new findings, observable only when human subjects solve visuomotor problems unimpeded and freely in a fully 3D and navigable physical setup, are surprising. Together, these complement and extend the conclusions of many past authors that behavior sequences are instances of particular visuomotor algorithms that seek out task related data during the performance of visuomotor tasks. Performing this classic task in a full 3D, dynamic, environment using both hands has revealed the full breadth of human behavior needed for its solution.

## Introduction

What exactly do humans look at, see, move to, touch, change, and reason about, while they solve visuospatial problems? By what mechanism do they accomplish any of these? These are not questions that are fully answered at this time. Even though our ancient ancestors implicitly knew that to solve most visuospatial tasks one may need to do more than just look, but also move about or manipulate the world by hand, these questions only surfaced in the literature during the last several decades, (e.g., in cognitive science, Gibson (1950) and Lederman & Klatzky (1987), in artificial intelligence, Barrow & Popplestone (1971), in robotics, Bajcsy (1985), in computer vision, Aloimonos et al. (1987)). The present work seeks to make progress towards answers for those questions.

The current paper presents a continuation of our past experimental work on active visual problem-solving (Solbach & Tsotsos 2023; Wu & Tsotsos 2025) that was inspired by the decades of important research by, among others, Yarbus (1967) and the Ballard-Hayhoe lab and collaborators such as Land and Tatler. Few other groups have put so much effort into studying how humans direct their gaze while performing common visuomotor tasks. Driving was an early study to link steering direction and gaze (Land & Lee 1994). Land's group also examined kitchen tasks, such as making tea (Land et al. 1999) while Hayhoe's group recorded subjects making a sandwich or copying building block configurations (Hayhoe 2000). Hayhoe's group went on with several studies on how gaze changes while walking (Bonnen et al. 2021; Matthis et al. 2022; Muller et al. 2023). The general task of eye guidance in both artificial and natural settings has been studied by several (Hayhoe 2000, Ballard et al. 1995, Tatler et al. 2011, Rothkopf et al. 2007, Triesch et al. 2003). Foci such as eye-hand coordination, eye-foot coordination, limited range of eye or head movement have provided valuable insights. Our own work follows the goals and aspirations expressed by Hayhoe (2000).

Specifically, here we extend the experiments described in Pelz et al. (2001), Ballard et al. (1995) and Ballard et al. (1992). They examined human visuomotor behavior during a block-copying task. Observers copied a pattern of colored blocks, provided as a model, using blocks from a resource pile. This was done both in simulation, using a mouse to move objects around on a monitor screen, and in a 3D real world, placing blocks on a wall to construct the model (however, all objects and actions related to a single 2D plane in front of the subject). Eye fixations, head movements, and finger or hand movements were recorded. The general conclusions of their experiments included: a) that the parameters of eye and head movements are set by global task constraints; b) that observers maintain hand-eye coordination by setting up a temporary, task-specific synergy between the eye and hand; c) that head movements displayed considerable flexibility and frequently diverged from the gaze change, appearing instead to be linked to the hand trajectories; d) that these temporary synergies simplify the coordination problem by reducing the number of control variables, and consequently the attentional demands, necessary for the task; and, e) that information extracted from the fixation point is used for certain computations only “just in time” when needed to solve the current goal. The block patterns were all two-dimensional ones (a flat layer of blocks) but many different block configurations were tested (up to 26 patterns of 8 blocks). The above studies involved between 3 to10 subjects. In Pelz et al. (2001), ten subjects performed the basic block-copying task, completing from 8 to 26 different patterns (trials), each consisting of eight blocks. One of their interesting observations was that the eye always arrives first, for the pickup and drop actions, followed by the head, and then the hand. Tatler at al. (2011) examined salience in the context of gaze allocation for natural scenes. They concluded that the classic single image salience models (e.g., Bruce & Tsotsos 2009), are unlikely to suffice and proposed a framework for gaze allocation on the basis of reward maximization and uncertainty reduction. We reached a related conclusion in Tsotsos et al. (2019) showing that rapid visual categorization is not guided by early salience-based selection.

Hayhoe (2017) provides a nice overview of their decades of research. The team has conceptualized visually guided actions as a sequence of sensory-motor decisions formalized within the framework of statistical decision theory, which structures the problem and provides the context for progress in vision and action. Hayhoe asserts that components of sensory-motor decisions include the task, which defines the behavioral goals, the rewards and costs associated with those goals, uncertainty about the state of the world, and prior knowledge. This provides an excellent platform from which our work attempts to replicate, extend, and test these assertions and results.

We now preview how our work differs, confirms or denies, and extends these previous studies.

1. As the title suggests, the free and active observer in a true 3D task space reveals the full scope of visuomotor behaviors used to complete this task. This is the first extension to the Pelz et al. (2001), Ballard et al. (1995) and Ballard et al. (1992) research (for convenience only, referred to as Ballard-Blocks). Whereas in their setups, subjects were seated facing either a computer monitor or a flat assembly board for the blocks, our experimental setup uses the full 3D space in which our subjects perform block-copying. We note a variety of visuomotor behaviors beyond gaze change.

2. Our experimental target, the blocks to copy, consists of 4, 8, or 12 cuboids in 12 configurations utilizing full 3D geometry and not only blocks in a plane. Whereas Ballard-Blocks permitted subjects to exploit free gaze change and this sufficed for completing the task, they make no mention of changes in viewpoint. In our setup viewpoint change, i.e, change in head position in 3 dimensions, is essential. Our model block configurations have a 'back side' whereas their models did not.
3. Although instrumented in similar ways to subjects in Ballard-Blocks, our subjects were untethered and were free to move. Some trials required them to maintain a fixed stance while freely moving their eyes, head and hands, while other trials allowed complete freedom of movement. Another difference is the recording of both hands in contrast to one finger.
4. We record a great many more subjects and trials than Ballard-Blocks permitting a better quantification of behavior and a more nuanced view of its distribution. Similarly to the scale of experiment in our previous work (Solbach & Tsotsos (2023) report 47 subjects over 846 trials, Wu & Tsotsos (2025) report 72 subjects with 864 trials), here, for block copying, we report 90 subjects performing 720 trials. The Ballard-Blocks papers report at most 10 subjects with up to 26 trials each.
5. In our previous 3D active visual search experiments, we found that there were many behaviors with no counterpart in classic 2D visual search (Wu & Tsotsos 2025). The same is true for 3D block copying. The most obvious one is that there was no need in Ballard-Blocks for fixations away from the blocks model or blocks resource and onto other points in the task environment because there was no navigation in order to achieve a new view. Our task could not proceed without environment fixation.
6. Figure 7 in Ballard et al. (1995) shows the fixation duration per block averaged over all the fixations in the model area and the total time per block for four subjects. The average fixation durations are quite similar for all their subjects. We test more experimental variants than they do but within each variant, we generally agree that saccade amplitude and fixation dwell time are quite similar across subjects.
7. Hayhoe & Ballard (2005) make several major points based on their experimental observations. The first is that of a 'just in time' strategy for gaze shifts. Their analysis of the spatial and temporal details of fixations suggested that the underlying decision process that moves the eyes leaves key decisions until just before they are required. This 'just-in-time' strategy of gaze shift led the team to the conclusion that gaze is not used to build a comprehensive memory of the world, but rather to acquire specific information at the exact moment it is required for a motor sub-task. However, our work questions this. How would a subject know where to fixate without some memory of location? For our Same-Different task (Solbach & Tsotsos 2023), model-building is essential because otherwise there would be nothing to compare one object to the other, no way to direct the next fixation to the other object. Our Block-Copying task included a dynamic world which forces a block search since there is no permanence to location memory. Overall, our data seems contrary to the just-in-time strategy as a general principle.
8. A second of their conclusions was their pro-active gaze strategy, that is, saccades are often made to a location in a scene in advance of an expected event. For them, eye movement patterns appear to be shaped by learnt internal models of the dynamic properties of the world; such fixation shifts could as easily be termed predictive. There is no question that learning matters. However, their example of the cricket player's expectation ignores the fact that it is the subject's current task to detect that event correctly and what has been learned previously is applied to that task. Our Block-Copying subjects exhibited such predictive gaze shifts but also much more complex gaze behaviors needed to interleave matching the model to what they are assembling (essentially the Same-Different task) and finding blocks whose positions are dynamically changing needed for the assembly (the Visual-Search task, Wu & Tsotsos 2025).

Supporting data and analysis will be presented for each of these in the remainder of the manuscript.

## Materials and Methods

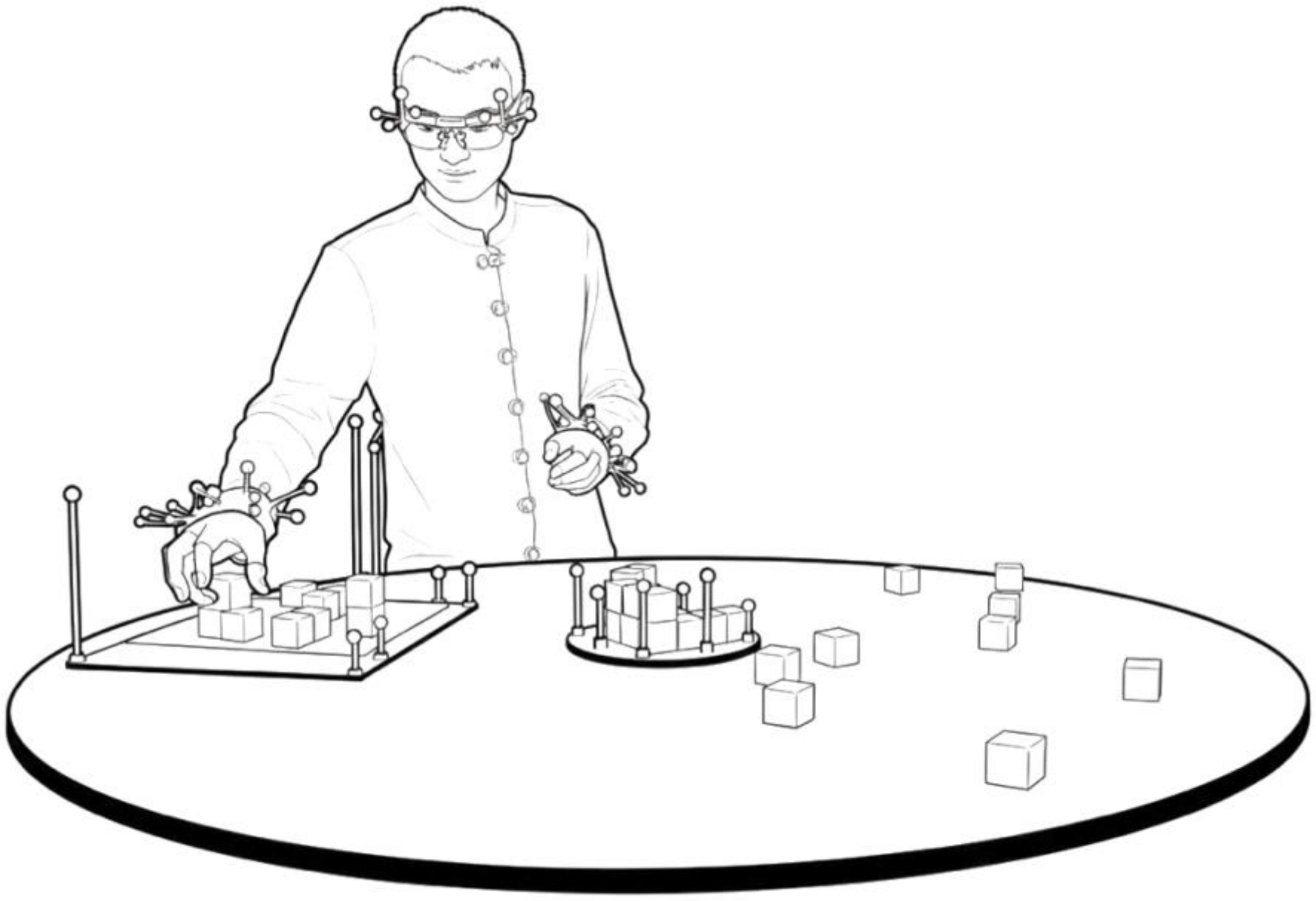

*Figure 1Illustration of a subject participating in our experiment. Equipped with head, hand, and eye-tracking devices.*

Task Description and Variables:

The task required subjects to stand and recreate an identical copy of a magnetic block model using scattered blocks, building the copy in a marked assembly area on a slowly rotating turntable. Figure 1 shows an illustration. The final copy needed to match the model in shape and color.

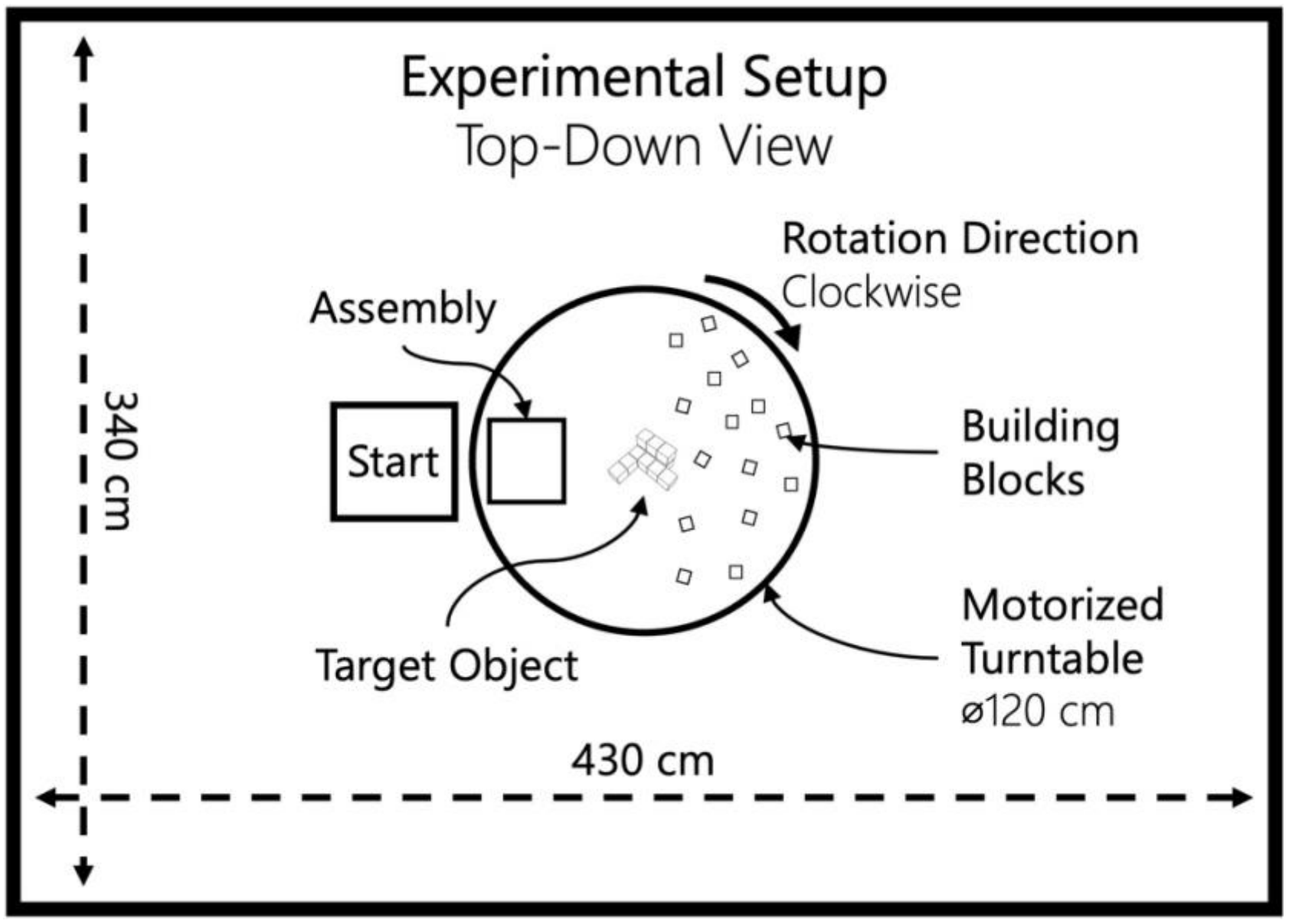

*Figure 2 Top-Down View of the Experimental Setup. The entire experimental area is 340cm by 430cm. At its center is a motorized turntable positioned with a diameter of 120cm. The starting position is marked with “Start” and remained the same across all trial. On the table three distinct areas are present: (1) the assembly area on which the object is required to be build, (2) the target object situated at the center of the table which shows the stimuli to be replicated in color and shape, and lastly (3) the area in which building blocks are situated.*

The primary task was a block assembly challenge requiring significant hand-eye coordination. For each trial, participants were instructed: “Using the parts on the table, assemble the object you see in the center of the table.” The task was governed by a set of rules to ensure consistency: participants began at a fixed starting position, built their assembly in a fixed area (assembly area) on the turntable, and were instructed not to perform in-hand assembly or pile up parts. Figure 2 provides an illustration of the experimental setup with dimensions. No time constraints were given for task completion. No feedback was provided at any time during the experiment.

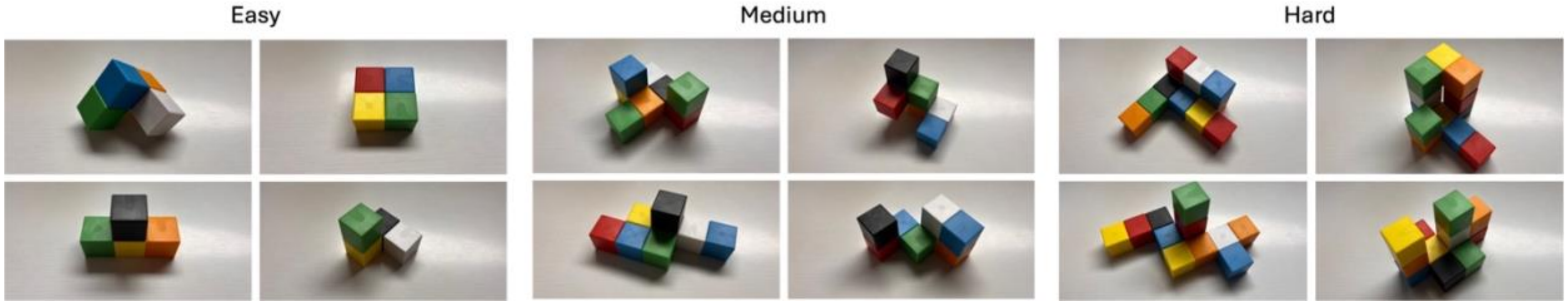

*Figure 3 Stimuli used in this study. 3 different complexity levels with 4 variations each. Easy objects are created from 4 magnetic cuboids, Medium from 8 cuboids and Hard from 12 cuboids. The color distributions stayed identically across all experiments.*

We explored a set of 4 independent variables (IVs) and numerous dependent variables (DVs) that cover the metrics of performance, oculomotor, and kinematics. The 4 IVs are: Stimulus Complexity (Easy, Medium, Hard) as shown in Figure 3, Turntable Rotation Speed (0, 5, 10, 15 RPM), Subject Mobility (Free and Restricted), and Trial Number (1-8). Three levels (Easy, Medium, Hard) of object complexity, corresponding to target objects made of 4, 8, and 12 cuboids, respectively. Four unique objects were available for each complexity level to prevent repetition across trials. Figure 3 illustrates the objects as used in the experiment. Additionally, we explored four different rotational speed settings for the turntable; 0, 5, 10 and 15 RPM. Lastly, “Subject Mobility” has two levels; “Restricted” and “Free.” In the “Restricted” condition, participants were required to remain at a fixed starting position. In the “Free” condition, they were allowed to move freely around. The 0 RPM turntable speed was only used in combination with the Moving condition.

This brings the entire configuration space to 21 configurations:

$$CS = \underbrace{4 \times 3}_{\text{Free}} + \underbrace{3 \times 3}_{\text{Restricted}} = 21$$

The DVs are as follows:

- Performance: Accuracy, Response Time
- Oculomotor: Number of Fixations, Fixation Duration, Saccade Amplitude
- Kinematic: Head Translation, Head Orientation, Hand Movement

A total of 90 participants ($M = 24.6$ years of age, $SD = 3.8$ years) were recruited for this study. The recruitment was done through public postings through blackboards, flyers, and group emails at York University. Given this recruitment strategy, the participant profile consisted primarily of university students (84%), with the remaining 16% drawn from the broader general public. Gender identification was not recorded for this study. The experiment was granted ethics approval by the office of research ethics at York University (Certificate #e2024-248).

In this study, color perception and stereopsis are critical for comparing natural vision. All participants were screened for color-blindness using standard Ishihara color plates prior to the stereoacuity check. We used the RANDOT® Stereotest kit to measure stereoacuity in arc seconds. To minimize variability from stereo-blindness or significantly reduced stereo vision, which as pointed out by (Dorman and van Ee, 2017) affects 5-30% of the population, we sought to recruit participants with normal stereo acuity, defined as 20 arc seconds or better. The results of each participant’s stereopsis test were recorded as part of their demographic data.

## Apparatus and Materials:

The experiment was conducted using a custom-integrated data acquisition platform, PESAO (Solbach and Tsotsos, 2020), which synchronized multiple hardware and software streams. The core apparatus consisted of a central turntable for presenting stimuli. The participant’s head and hand movements were tracked using a high-fidelity motion tracking system (OptiTrack) at 120 Hz. For the hand-eye coordination task, participants wore tracking gloves equipped with markers to capture the 6D pose of each hand. Figure 4 illustrates the hand tracking gloves.

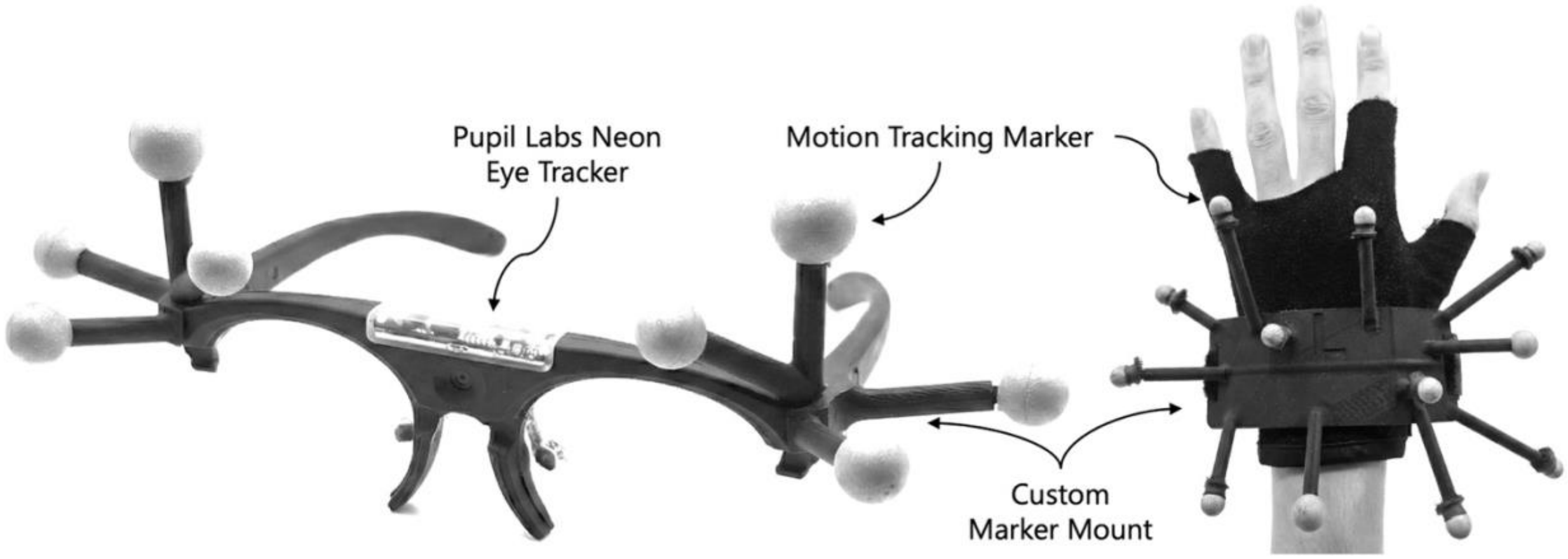

*Figure 4 Pupil Neon eye-tracking glasses with our custom-designed motion tracking attachments (left) and hand-tracking gloves with custom-designed motion tracking attachments (right).*

The experimental setup is designed to allow for natural problem-solving. The subjects are untethered and can freely move within a 340 cm × 430 cm area. The turntable is positioned in the center of the environment and measures 120cm in diameter. The target object (the object to be copied) is positioned at the turntable’s center point. Building blocks and the assembly area are positioned across from each other on the table to encourage movement for the unrestricted mobility trials, while for the restricted mobility trials they are placed within the subject's reach. The starting point and stationary position for the “restricted” mobility setting is marked by a square on the floor adjacent to the turntable (marked as 'Start' in Fig. 2). The turntable, if rotating, is always spinning in a clockwise direction. Lastly, subjects were wearing hand tracking gloves with attached custom marker mount. With this we tracked left and right wrist (their location in space). We then used the wrist location as a proxy for the hand’s palm location by measuring the subject’s center of the palm to the marker mount. Figure 2 illustrates a top-down view of the described experimental setup.

Participants wore a Pupil Neon eye-tracking headset, which recorded binocular eye data at 200 Hz and a first-person scene camera view (1600 × 1200px at 30 Hz). The headset was fitted with custom marker mounts to securely install 8 motion tracking markers. Figure 4 shows the adapted eye-tracking device. Ambient and task-area lighting was standardized and monitored. A Yoctopuce lux meter was used to measure illuminance once per session. Measurements were taken on the surface of the assembly table and at three locations on the floor (averaged for an ambient reading). Light sources were adjusted to provide equal illumination for all sessions (~350 lx for the table and ~200 lx for ambient light).

The assembly task utilized sets of simple magnetic cuboids (2.5cm × 2.5cm × 2.5cm). The complexity of the target object was determined by the number of cuboids required for its assembly (4, 8, or 12).

Procedure:

Each participant attended a single session lasting approximately 30 minutes. Upon arrival and after providing informed consent, they underwent the RANDOT® stereopsis screening and color test. For the stereo test, participants had to reach at least 40 arcsec (average healthy human) and for the color test participants had to reach at least 12 or more correct plates out of the standard 14-plate set of the Ishihara color vision test. The data of participants who did not meet this requirement were excluded from the analysis. Participants were then fitted with the appropriate headgear, hand-tracking gloves, and the table was adjusted to their height in accordance with the CCOHS [1](Canadian Centre for Occupational Health and Safety). Each session consisted of 8 trials in total. The conditions for object complexity, turntable speed, and allowed movement were randomly determined based on a standard Gaussian distribution, and placement of objects for the stationary turntable was determined by subject arm length.

Each trial proceeded as follows. The subject faced away from the turntable, standing on the start mat, looking towards the blackout curtains surrounding the entire experimental setup. While the subject faced away, the trial was set up by placing a target object in the center of the turntable, the position of the building blocks was randomized, and if required for the trials where (the subject is not allowed to move and turntable not rotating) repositioned around the assembly area to be within reach. Once the trial is set up, recording is started, the turntable speed is set, and the subject receives a verbal starting signal together with the information on whether leaving the starting position is permitted. This marks the start of the trial from which we record all DVs for each particular trial. When the subject is done, they are instructed to provide a verbal signal back to us, such as ‘I’m done.’ Upon this, we stop the recording, and the subject is asked to return to the starting position and face away from the turntable. Important to note is that the subject is instructed to place priority on the correctness of recreating the blocks rather than response time, and no time constraints are imposed.

Because eye, head, and hand movements are biomechanically coupled during untethered 3D tasks, all kinematic and oculomotor metrics are defined within explicit reference frames to avoid confounding:

- Eye-in-Head (Oculomotor): Saccade amplitudes and fixations are computed from the Pupil Neon binocular gaze signal strictly in the head-centered (eye-in-head) coordinate frame. Consequently, saccade amplitude reflects rotation of the eye within the orbit, independent of simultaneous head rotation (i.e., it is distinct from world-referenced gaze shifts).
- Head-in-World (Head Kinematics): Head translation (cumulative 3D path length) and head orientation (cumulative angular displacement) are measured in the world (room) coordinate frame via the OptiTrack markers mounted on the eye-tracking headset.
- Hand-in-World vs. Body Motion (Hand Kinematics): Left and right hand positions are tracked in the world coordinate frame using the wrist-mounted markers (offset to the palm center). Because dedicated torso tracking was not used, world-frame hand translation reflects the combined displacement of manual reaching and whole-body locomotion; we therefore interpret hand translation alongside head translation (as a proxy for whole-body displacement) and the Restricted-mobility condition, where locomotion is eliminated.

[1] The Canadian Centre for Occupational Health and Safety (CCOHS) is Canada's federal agency dedicated to promoting workplace health and safety through ergonomic standards and injury-prevention resources.

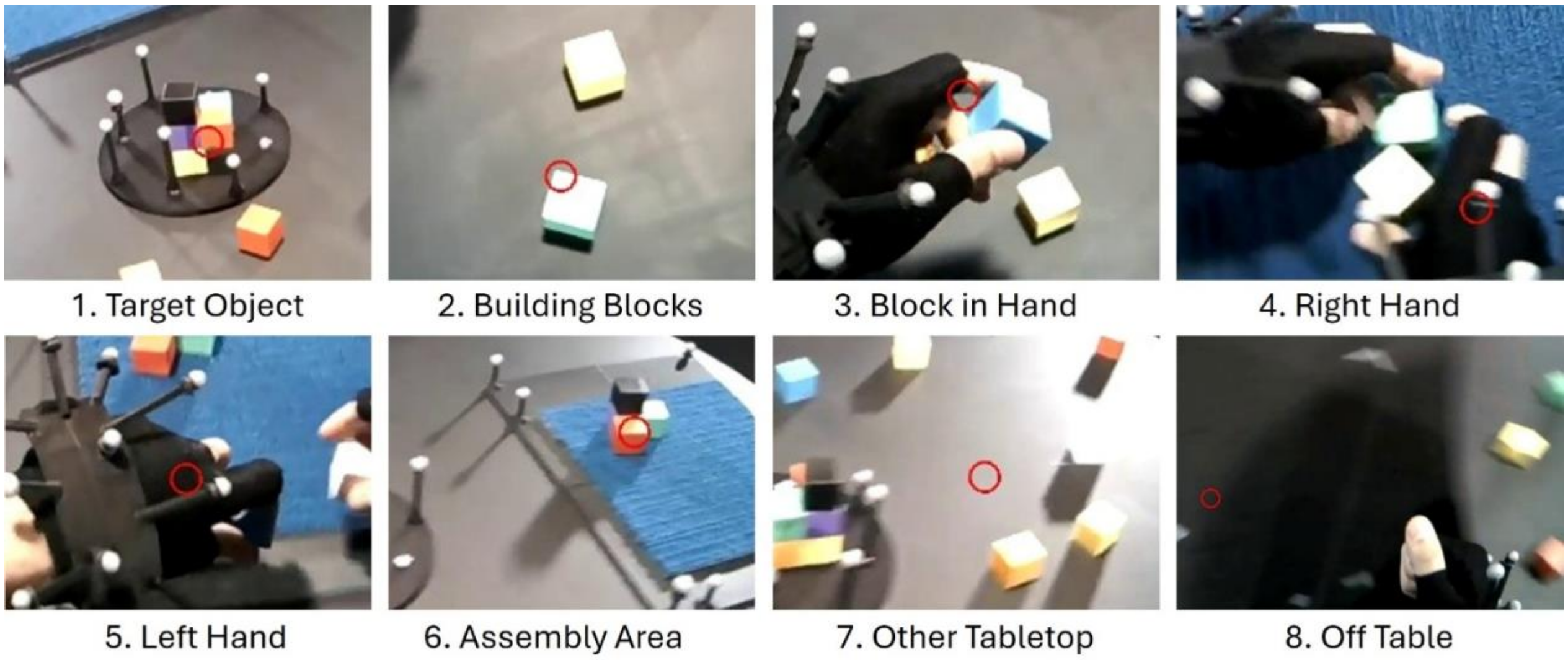

*Figure 5 All 8 fixation classes displayed as used in this study. 1. Target Object: The fixation lands on the center area of the turntable where the ‘target object’ is located. 2. Building Blocks: The fixation lands on the area of the turntable where the ‘building blocks’ are located. This is a loose assembly of single cuboids used to recreate the target object. The building blocks area is opposite of the assembly area on the table (or within arm’s reach in the stationary and 0 RPM setting). 3. Block in Hand: The fixation lands on a block that is held in one of the two hands. 4. Right Hand: The fixation lands the right hand itself rather than a block if one is held. 5. Left Hand: The fixation lands the left hand itself rather than a block if one is held. 6. Assembly Area: The fixation lands on the assembly area which is marked by the blue mat. Any fixation that lands on the blue area is considered an ‘Assembly Area’ fixation. 7. Other Tabletop: The fixation lands anywhere on the table that is not the assembly area, target object or building blocks. 8. Off Table: The fixation lands anywhere that is not the table or the hands, i.e. the floor, curtains, etc.*

Lastly, to characterize what participants fixated during active 3D assembly, all fixation frames were extracted from the Pupil Neon first-person scene camera and classified automatically via Google's Antigravity using Gemini 4 Neon into one of eight mutually exclusive semantic categories: Target Object, Building Blocks (gaze landing directly on a loose cuboid on the tabletop), Block in Hand, Right Hand, Left Hand, Assembly Area, Other Tabletop (empty tabletop surface between loose blocks), and Off Table (surrounding room and environment) (Figure 5). For classification, the model was supplied with written category descriptions and canonical exemplars, processing overlapping chronological frame windows that combined full-frame egocentric images with zoomed crops centered on each fixation point. To verify classification reliability, a randomly selected 30% subset of fixations was manually validated, confirming an accuracy of 97.8%. In addition, to evaluate the "just-in-time" gaze hypothesis directly, tabletop block pickups were annotated using the same automated pipeline (manual 30% validation with 96.3% accuracy) to identify delayed memory-guided pickups, defined as instances in which a participant fixated a target cuboid, shifted gaze away for two or more intervening fixations, and subsequently grasped that same cuboid without re-fixating it immediately prior to contact.

## Results

To empirically evaluate the 3D visuomotor behaviors and extensions to the Ballard-Blocks paradigm outlined in the Introduction, we organize our findings across 90 participants and 720 trials into three domains: Performance, Oculomotor, and Kinematics. First, we assess how 3D geometric complexity, turntable dynamics, and physical mobility constraints affect overall task efficacy through objective Performance metrics (accuracy and response time). Second, we examine how dynamic instability and restricted viewpoint control alter visual sampling strategies through Oculomotor measures (fixation count, fixation duration, saccade amplitude, and delayed memory-guided pickups), providing the empirical basis for evaluating classic findings such as fixation dwell-time stability and the generality of "just-in-time" gaze. Finally, we characterize whole-body viewpoint control and bimanual coordination through Kinematic analysis (head translation, head orientation, and hand movement). Across all three domains, we also test for short-term trial-by-trial adaptation, reserving the direct theoretical synthesis and comparison with Ballard-Blocks for the Discussion.

Each plot in this section visualizes a single dependent variable (y-axis) as a function of two independent variables: one on the x-axis (either Stimuli Difficulty or Trial Number) and a second encoded by color and marker style in the legend (either Subject Mobility or Turntable Rotation Speed). Unless otherwise noted, data in each plot are pooled across all levels of the remaining two independent variables. Markers represent condition means, vertical error bars denote 95% confidence intervals, and the horizontal dotted line indicates the grand mean (Abs. Mean) across all trials. For difficulty-grouped plots, sample sizes (n) are listed along the bottom axis.

## Qualitative Visuomotor Trajectories and Fixation Taxonomy

Figure 6 illustrates the full 3D spatiotemporal scale of participant behavior across three representative trials spanning our core experimental dimensions: a static turntable with free movement (Figure 6 top panels: 0 RPM, Free; Subject 24, Trial 3), a rotating turntable with restricted mobility (Figure 6 middle panels: 5 RPM, Restricted; Subject 82, Trial 2), and a fast-rotating turntable with free movement (Figure 6 bottom panels: 15 RPM, Free; Subject 81, Trial 1). To maintain visual clarity, each trial is presented as a horizontal pair across three rows (top: 0 RPM, middle: 5 RPM, bottom: 15 RPM), separating eye and head trajectories on the left (color-coded by semantic fixation category) from bimanual hand positions at hand-related fixations on the right (distinguishing left and right hands).

Even at a glance, these three trials demonstrate a marked departure from seated, planar block-copying (Ballard et al., 1995; Pelz et al., 2001). In the static 0 RPM trial (Subject 24, Trial 3; Hard complexity), the participant actively repositions around the stationary apparatus to inspect occluded faces of the 3D model, accumulating 211 fixations, 8.37 m of head translation, and 37.52 m of combined hand movement over 72.10 s, with 32.2% of fixations landing on empty tabletop space (15.6%) or off-table regions (16.6%). Under restricted mobility at 5 RPM (Subject 82, Trial 2; Medium complexity), head translation remains tightly localized (7.36 m over 72.54 s and 6.0 turntable revolutions; 153 fixations), yet both hands still sweep across 29.67 m to intercept moving cuboids and build on the rotating assembly mat. When both the turntable and observer are free to move at 15 RPM (Subject 81, Trial 1; Medium complexity), visuomotor activity expands dramatically: over 85.80 s and 21.5 turntable revolutions, the participant logs 214 fixations, 58.12 m of head translation, and 116.29 m of combined hand movement, with more than half of all fixations (55.6%) directed to empty tabletop regions (40.2%) or off-table space (15.4%) to coordinate locomotion and interception.

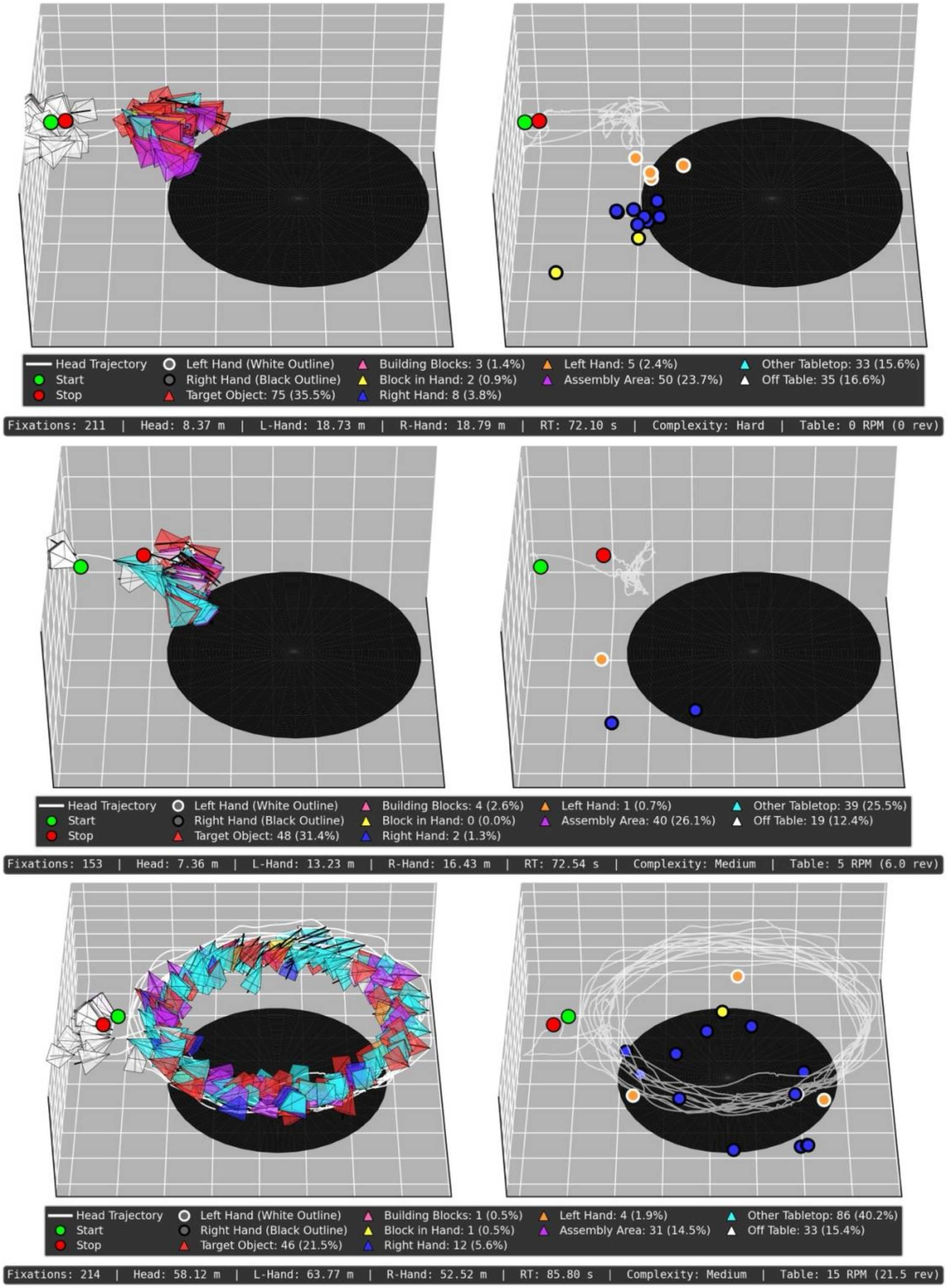

*Figure 6 3D spatial trajectories during active block assembly across three turntable rotation speeds: 0 RPM (top), 5 RPM (middle), and 15 RPM (bottom). Left: Head trajectories (white line; green start, red stop) and all gaze fixation frusta color-coded by category. **Right:** Corresponding hand positions plotted exclusively for hand-related fixations, with left-hand fixations outlined in white and right-hand/block-in-hand fixations outlined in black. Legends and summary bars beneath each row report fixation distributions and trial metrics.*

Across the full dataset of 90 participants and 720 trials ($N = 150,579$ labeled fixations), Table 1 summarizes the global distribution of gaze across the eight fixation categories.

*Table 1Global distribution of labeled fixations across all 90 participants and 720 trials ($N = 150,579$).*

| ID | Fixation Category | Total Fixations | Share (%) |
|:---:|:---|---:|---:|
| **1** | Target Object | 42,426 | 28.18% |
| **2** | Building Blocks | 5,931 | 3.94% |
| **3** | Block in Hand | 2,403 | 1.60% |
| **4** | Right Hand | 3,978 | 2.64% |
| **5** | Left Hand | 3,411 | 2.27% |
| **6** | Assembly Area | 36,252 | 24.08% |
| **7** | Other Tabletop | 42,480 | 28.21% |
| **8** | Off Table | 13,698 | 9.10% |
| | **Total** | **150,579** | **100.00%** |

While core task structures, i.e. the Target Object (28.18%), Assembly Area (24.08%), and loose Building Blocks (3.94%) account for 56.20% of all fixations, over one-third of visual sampling (37.31%, or 56,178 fixations) falls on Other Tabletop (28.21%) and Off Table (9.10%) regions. Unlike 2D planar block-copying, where gaze rarely leaves the model, resource pile, or assembly area, active 3D problem-solving requires substantial environmental and spatial-context fixations to guide locomotion, monitor moving workspace geometry, and plan viewpoint changes. Direct fixations on the hands and held blocks account for the remaining 6.51% (Right Hand: 2.64%, Left Hand: 2.27%, Block in Hand: 1.60%), reflecting balanced bimanual involvement.

## Performance Results

Overall, participants achieved high global success rates, with a mean accuracy of approximately 85% across all conditions. However, performance metrics revealed distinct trade-offs between task complexity, stimulus dynamics, and physical constraints.

A three-way repeated measures ANOVA on accuracy revealed significant main effects for Difficulty ($F(2, 178) = 45.2$, $p < .001$) and Rotation Speed ($F(3, 267) = 62.1$, $p < .001$).

Figure 7 highlights the effect of Mobility on accuracy. The analysis revealed a significant interaction between Mobility and Difficulty ($F(2, 178) = 8.9$, $p = .003$). Interestingly, in "Easy" tasks, restricting mobility actually improved accuracy (Restricted mean $\approx$ 88% vs. Free $\approx$ 81%). However, this trend reversed in the "Hard" condition, where restricting mobility significantly hampered performance (Restricted $\approx$ 75% vs. Free $\approx$ 83%).

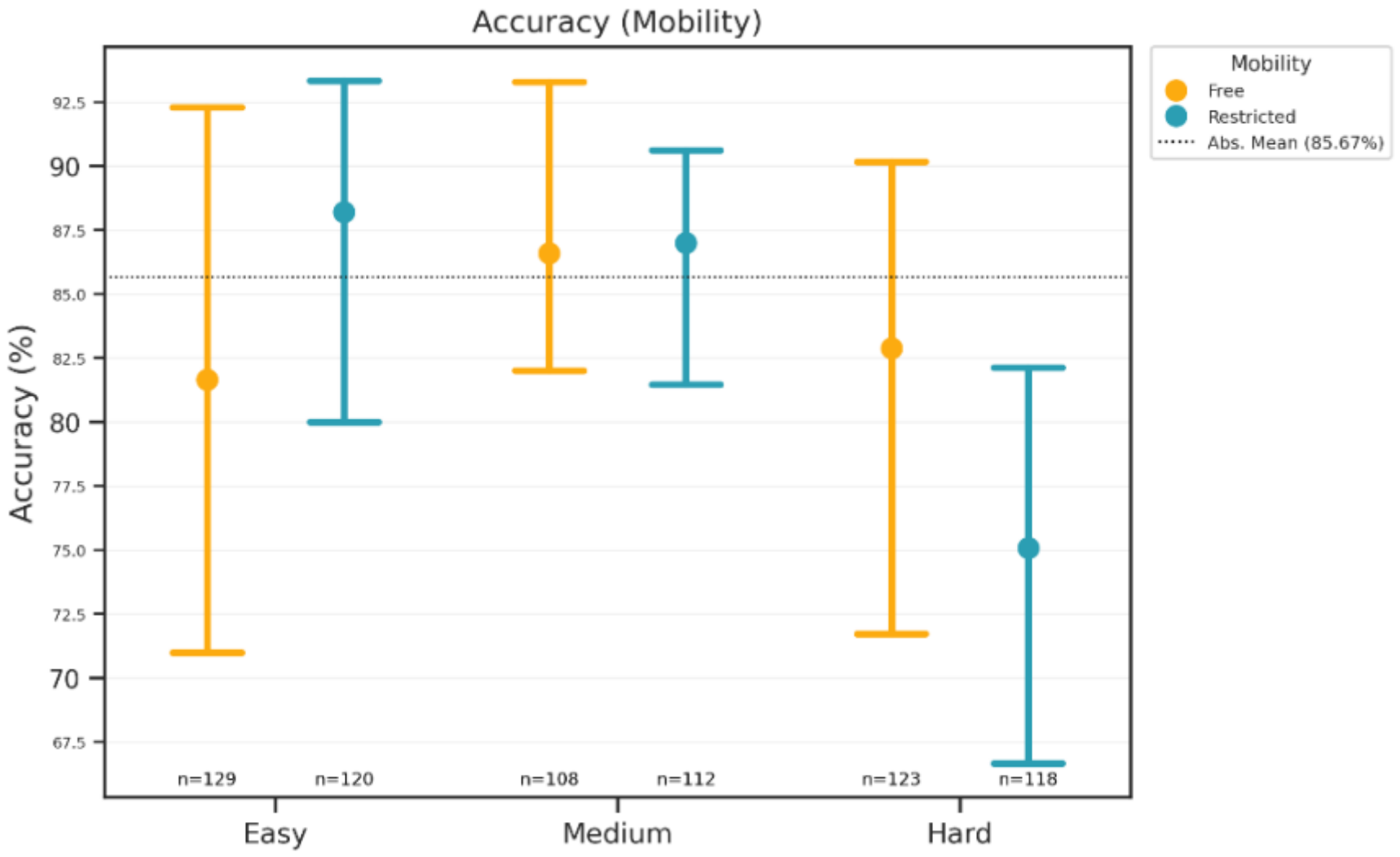

*Figure 7 Accuracy (%) as a function of Stimuli Difficulty (x-axis) and Subject Mobility (color), pooled across Turntable Rotation Speed and Trial Number. The dotted line indicates the grand mean (85.67%).*

Response time analysis mirrored the accuracy findings but exhibited even stronger effects for stimulus dynamics.

Response Time is measured as the duration of time between the starting signal (“The subject can begin the trial”) to the termination of the trial (“Subject indicated that the assembly was finished”). Rotation Speed imposed a substantial temporal cost ($F(3, 267) = 115.6$, $p < .001$). Regardless of difficulty, response times were fastest at 0 RPM and slowest at 15 RPM. The variance in response time also increased with speed; at 15 RPM in the "Hard" condition, the interquartile range is nearly double that of the static condition, suggesting that rapid rotation forces some participants into a much longer search strategy. On average a subject required 84.23s to finish the task.

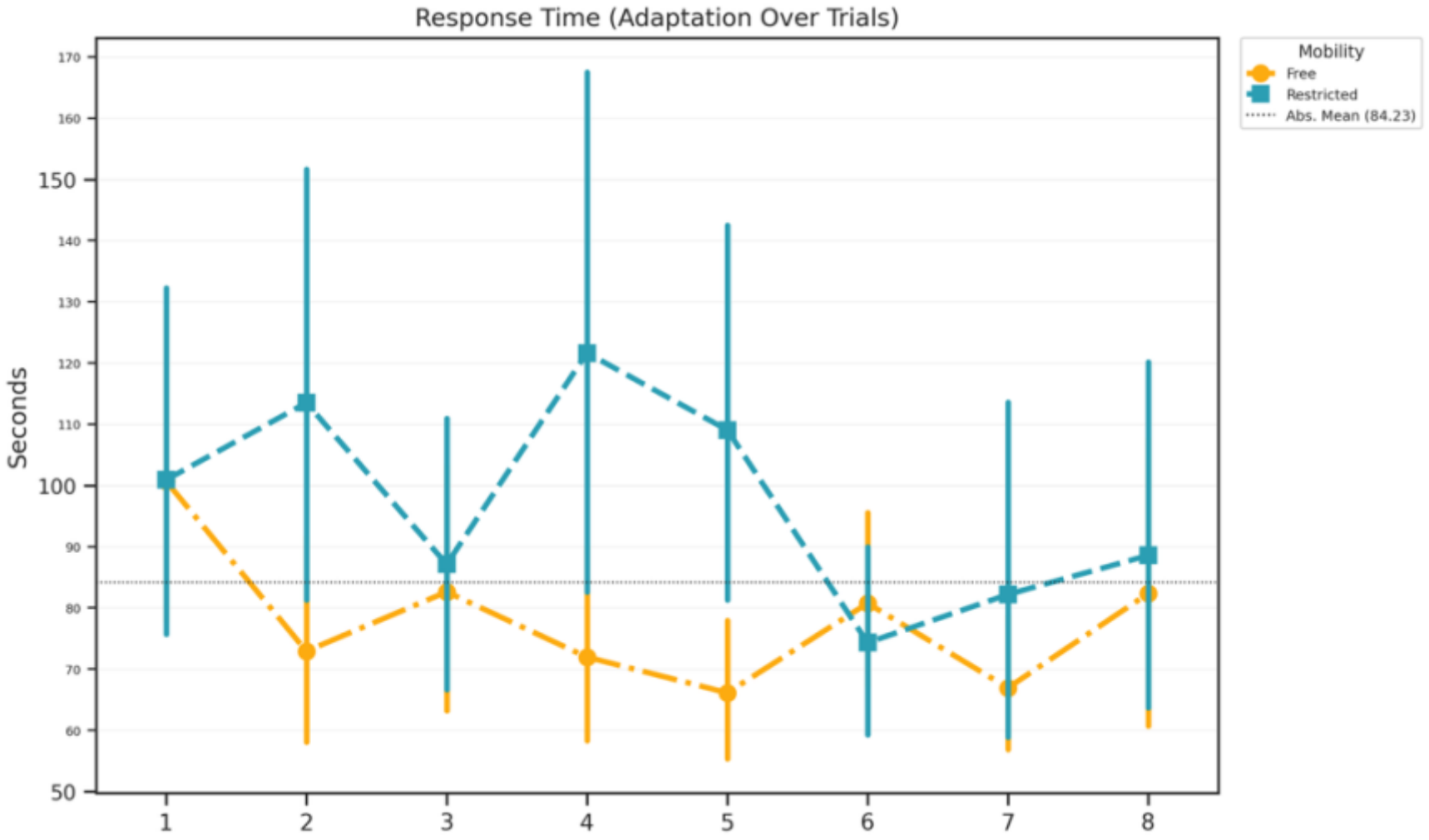

*Figure 8 Response time (s) as a function of Trial Number (x-axis) and Subject Mobility (color/line style), pooled across Stimuli Difficulty and Turntable Rotation Speed. The dotted line indicates the grand mean (84.23 s).*

Finally, we examined whether performance improved over the course of the experiment. The main effect of Trial (1 through 8) was not statistically significant for either Accuracy ($F(7, 623) = 1.12$, $p = .34$) or Response Time ($F(7, 623) = 1.85$, $p = .07$).

In particular, Figure 8 shows response time (in seconds) across Trials 1 through 8 for Free and Restricted mobility, relative to an absolute mean of 84.23 s. Both conditions begin near ~101 s in Trial 1. Free mobility then remains below the absolute mean throughout Trials 2–8 (~66–83 s). Restricted mobility stays above the mean in Trials 1–5 (peaking at ~122 s in Trial 4), dips below it in Trials 6–7 (~74–82 s), and returns above it in Trial 8 (~89 s). Neither trajectory shows a monotonic trend, and Restricted exhibits wider error bars that overlap with Free in most trials.

## Oculomotor Results

Analysis of eye-tracking metrics reveals that participants fundamentally altered their visual sampling strategy in response to increased environmental dynamics and physical constraints.

The number of fixations served as the primary indicator of visual processing load. On average, subjects required 226 fixations per trial.

We observed a robust main effect of Rotation Speed ($F(3, 267) = 132.4$, $p < .001$). The oculomotor system compensated for higher object velocities by significantly increasing the sampling rate. In the "Hard" condition, the mean number of fixations nearly doubled (~200 vs. ~400) as rotation speed increased from 0 to 15 RPM.

Mobility also played a significant role in fixation frequency ($F(1, 89) = 19.8$, $p < .001$). Figure 9 illustrates that participants made significantly more fixations when their mobility was restricted compared to the free condition. This effect was present in all difficulty levels but most dominant in the "Hard" tasks, i.e., ~310 vs. 450 fixations.

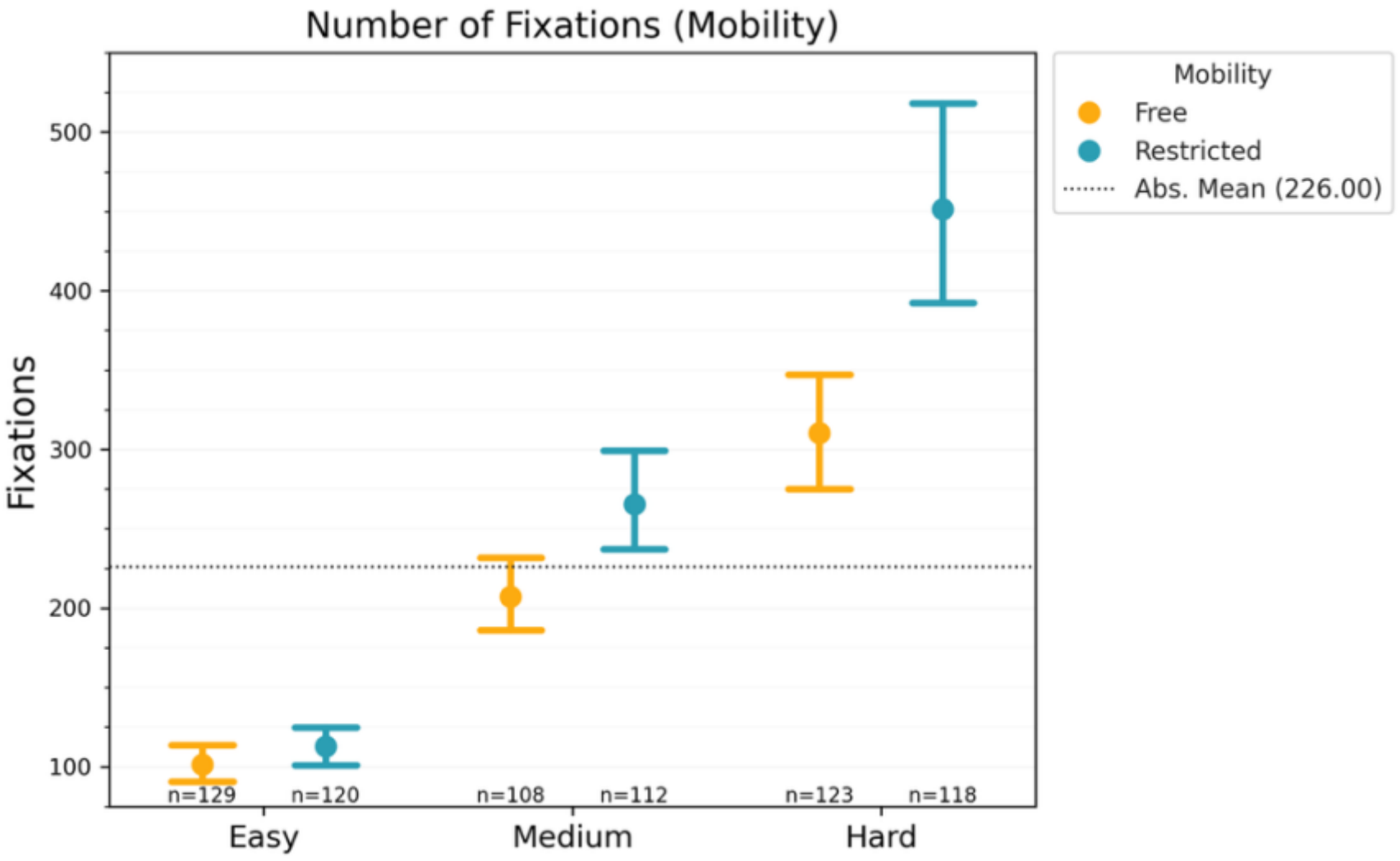

*Figure 9 Number of fixations as a function of Stimuli Difficulty (x-axis) and Subject Mobility (color), pooled across Turntable Rotation Speed and Trial Number. The dotted line indicates the grand mean (226.00 fixations).*

Figure 10 shows fixation duration across Easy, Medium, and Hard difficulty levels for Free and Restricted mobility, relative to an absolute mean of 279.03 ms. The Free condition exhibits higher central values than Restricted across all difficulties. Free values sit above the absolute mean in Easy and Medium trials (~287 ms) before dropping below it in Hard (~276 ms). Restricted values remain below the absolute mean throughout (~275 ms, ~268 ms, and ~273 ms). Error bars are consistently wider for Restricted mobility and overlap between conditions at every level.

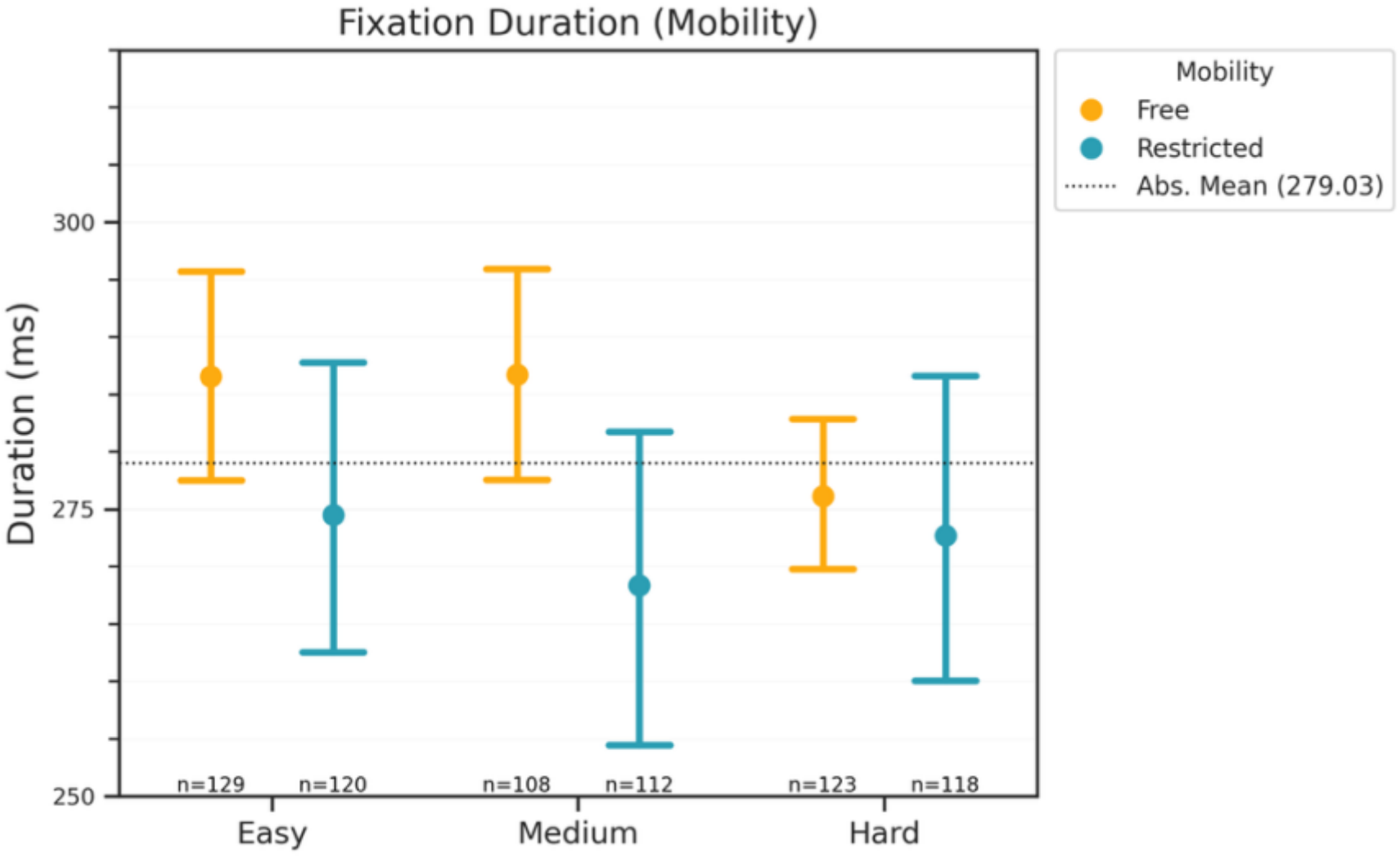

*Figure 10 Fixation duration (ms) as a function of Stimuli Difficulty (x-axis) and Subject Mobility (color), pooled across Turntable Rotation Speed and Trial Number. The dotted line indicates the grand mean (279.03 ms).*

Figure 11 shows fixation duration across Easy, Medium, and Hard difficulties for four rotation speeds (0, 5, 10, and 15 RPM), relative to an absolute mean of 279.03 ms. Central values span ~266 ms to ~292 ms. Across all difficulties, 5 RPM remains above the absolute mean—peaking in Medium (~292 ms) and Hard (~286 ms)—while 15 RPM remains below it. In Easy, 10 RPM is highest (~291 ms), while 0 RPM in Medium is lowest overall (~266 ms). Error bars overlap substantially across speeds within each difficulty.

While there was a trend toward shorter fixations at higher speeds ($F(3, 267) = 8.5$, $p < .001$), the mean duration remained relatively stable around 260-280 ms. The effects were statistically significant but functionally subtle compared to fixation counts

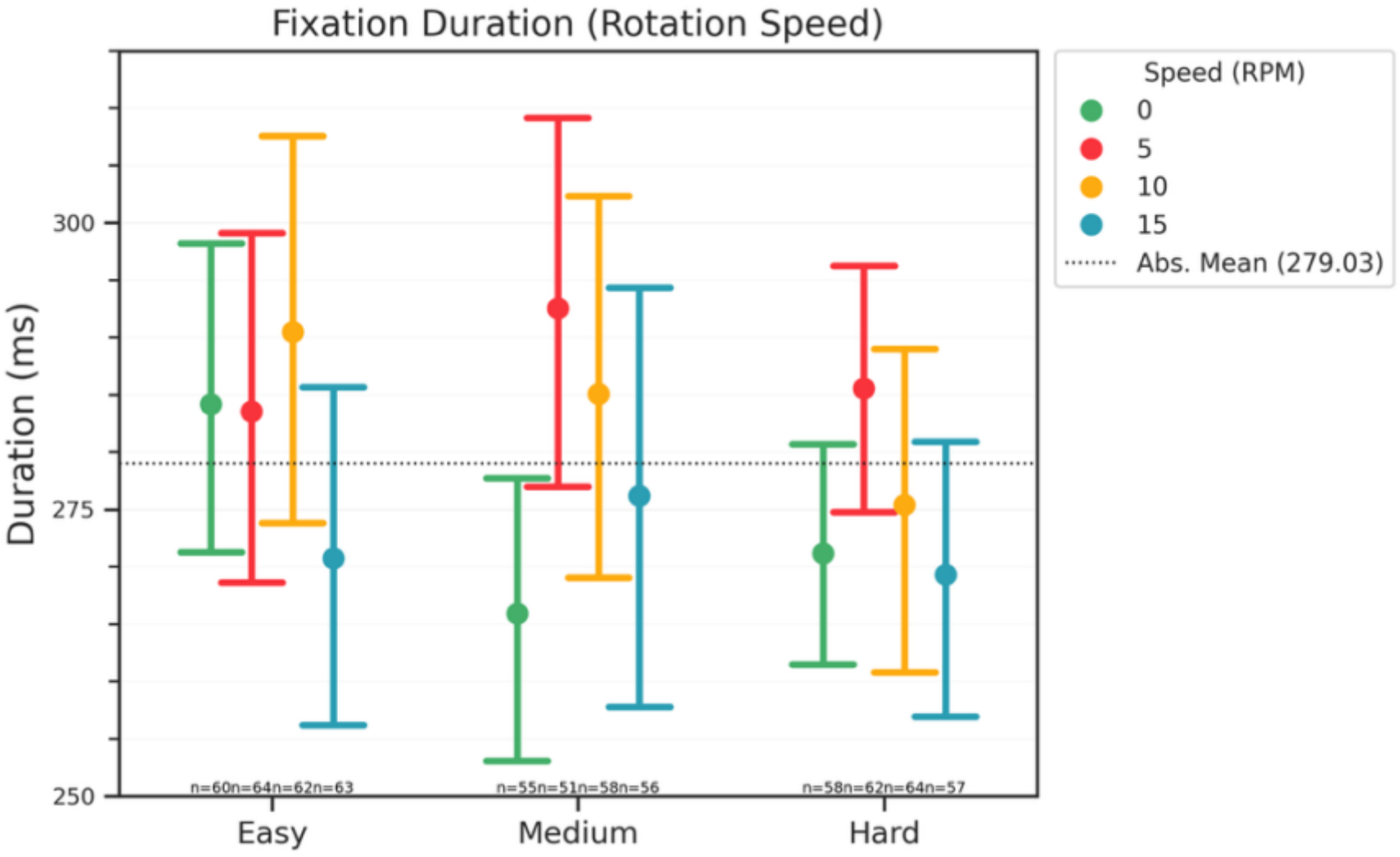

*Figure 11 Fixation duration (ms) as a function of Stimuli Difficulty (x-axis) and Turntable Rotation Speed (color), pooled across Subject Mobility and Trial Number. The dotted line indicates the grand mean (279.03 ms).*

Saccade Amplitude guides visual behaviour. A strong main effect of Rotation Speed ($F(3, 267) = 98.2$, $p < .001$) indicates a change of behaviour in visual observation. Figure 12 demonstrates a clear inverse monotonic relationship: as the object rotated faster, saccades became smaller. Mean amplitude dropped from ≈ 14.5° in static conditions to ≈10° at 15 RPM.

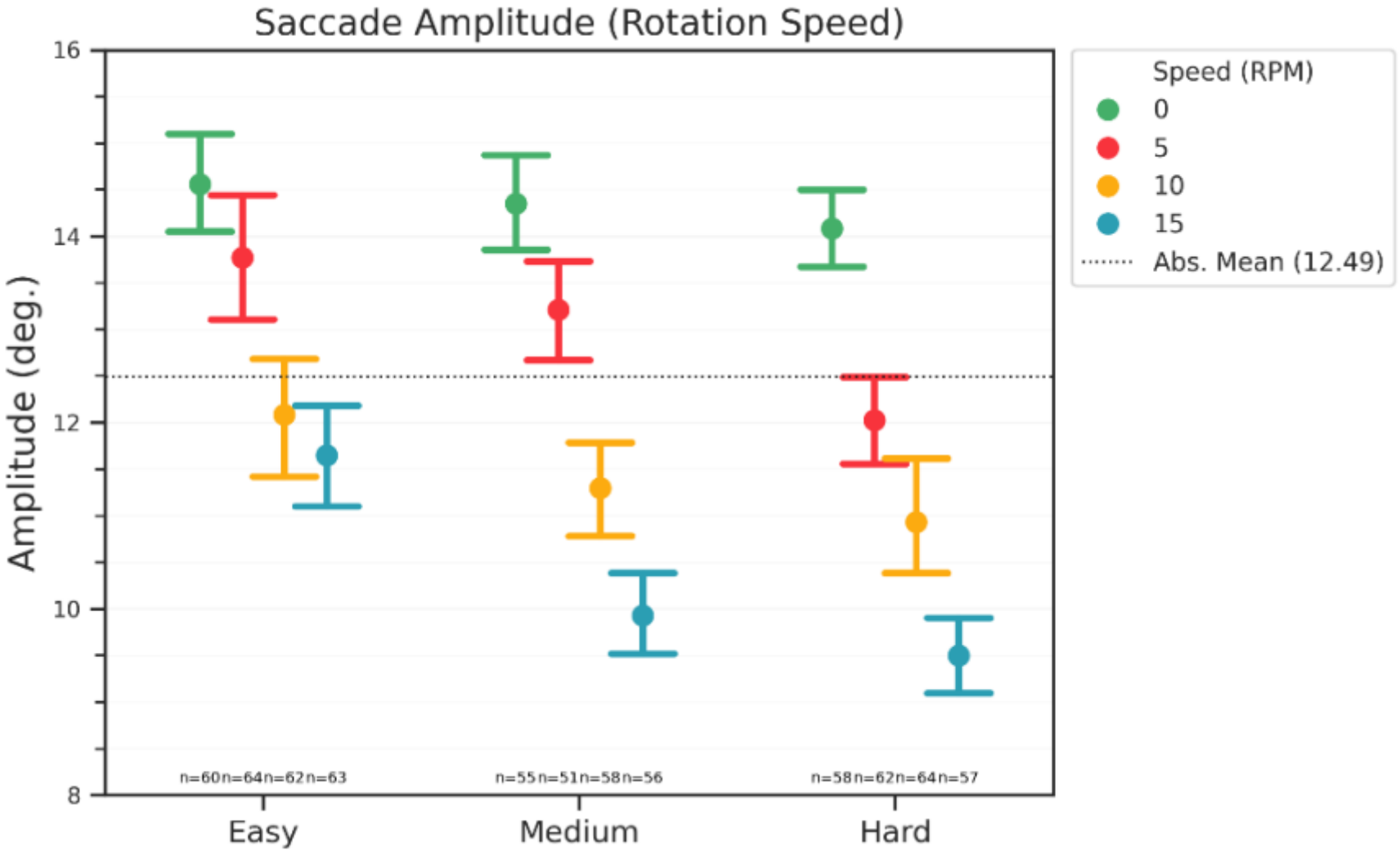

*Figure 12 Saccade amplitude (deg.) as a function of Stimuli Difficulty (x-axis) and Turntable Rotation Speed (color), pooled across Subject Mobility and Trial Number. The dotted line indicates the grand mean (12.49°).*

Figure 13 highlights the significant effect of Mobility on saccade amplitude ($F(1, 89) = 15.6$, $p < .001$), showing that participants consistently made smaller saccades when their movement was restricted. While saccade amplitude decreases steadily with increasing difficulty in both conditions, Free mobility remains above the absolute mean (12.49°) across all levels (~13.8°, ~13.0°, and ~12.7°), whereas Restricted mobility remains below it (~12.1°, ~11.1°, and ~10.3°). Across every difficulty level, the two conditions remain clearly separated, with non-overlapping error bars.

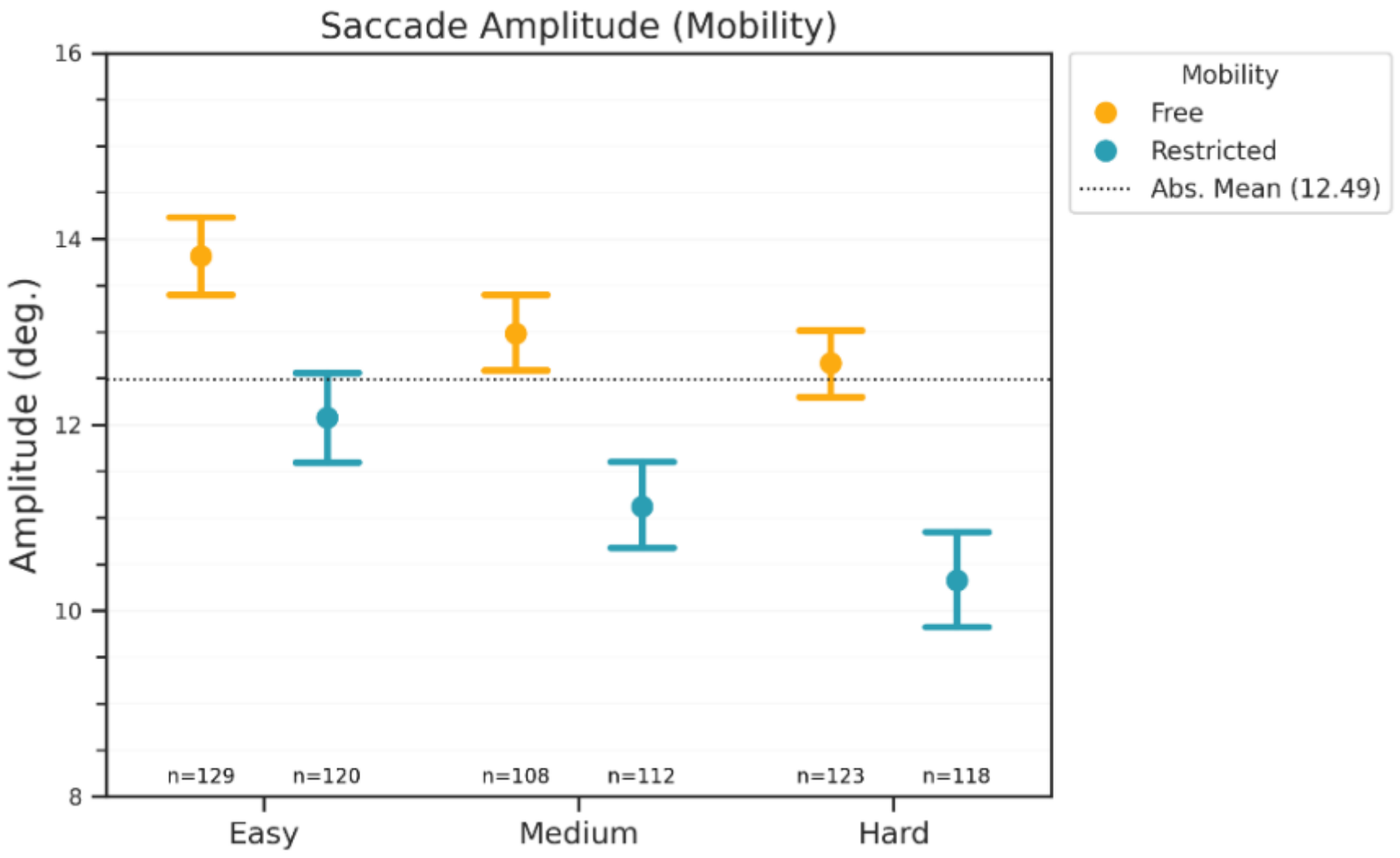

*Figure 13 Saccade amplitude (deg.) as a function of Stimuli Difficulty (x-axis) and Subject Mobility (color), pooled across Turntable Rotation Speed and Trial Number. The dotted line indicates the grand mean (12.49°).*

To directly test whether participants rely strictly on a "just-in-time" gaze strategy when acquiring building blocks, we analyzed the temporal relationship between target fixation and manual grasp across all tabletop pickups. Across 5,814 tabletop pickups in total, 2,367 were classified as delayed memory-guided pickups, yielding a median rate of 40.7% across participants (range: 10.17%–42.86%). Crucially, every participant in the study exhibited this behavior.

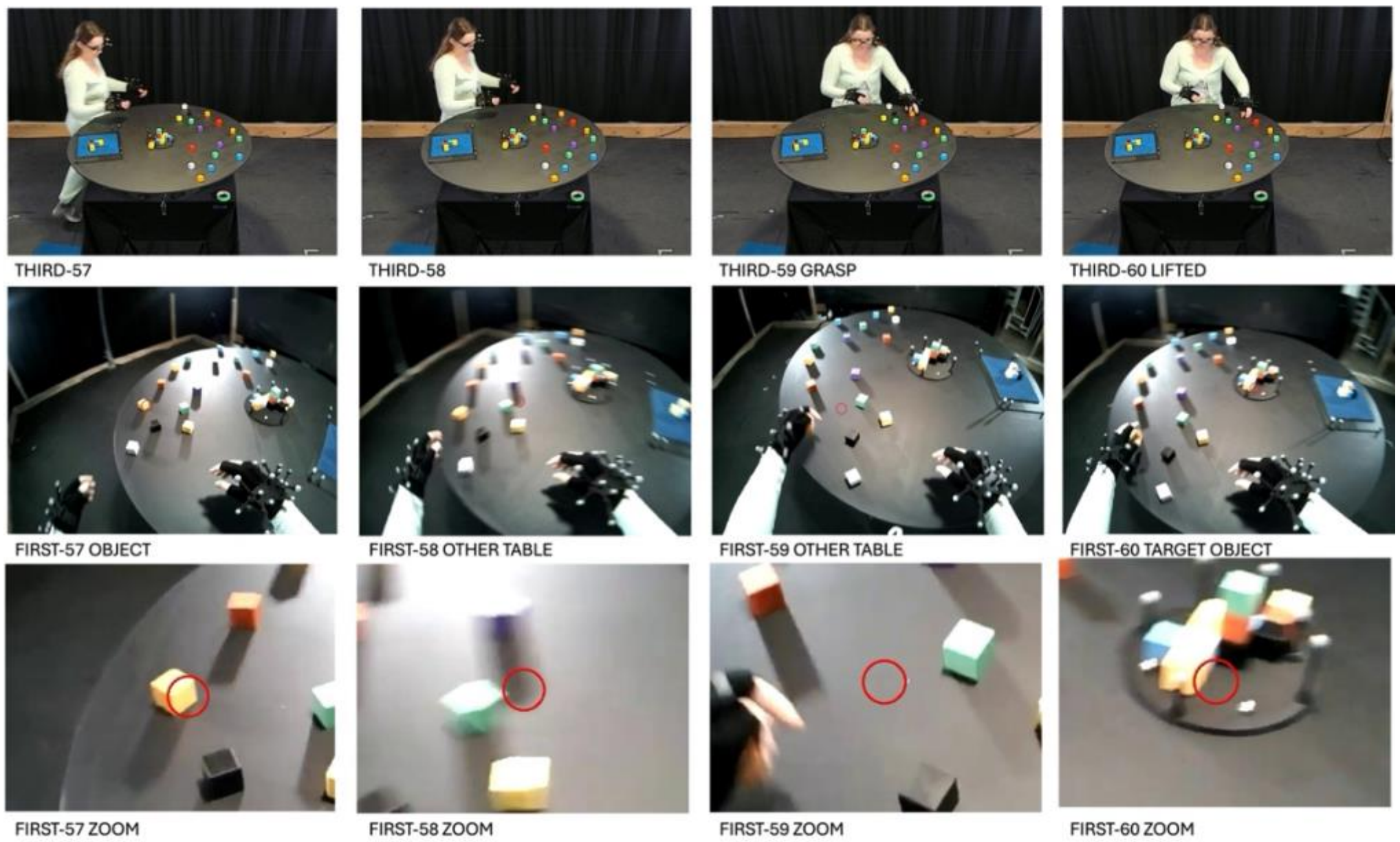

*Figure 14 Representative chronological sequence of a delayed memory-guided cuboid pickup during a static turntable trial (Subject 81, Trial 7; 0 RPM), illustrating that participants frequently grasp loose blocks without foveating them immediately prior to contact. Each column corresponds to a sequential fixation event (fixations 56 through 59), displayed across three synchronized views: the top row shows the third-person overhead room camera during the approach, grasp, and lift (seq=57 to 59); the middle row shows the corresponding first-person egocentric scene camera frames from the Pupil Neon headset (FIRST 56 to 59); and the bottom row shows zoomed crops centered on the participant's point of gaze, marked by the red circle (ZOOM 56 to 59). At fixation 56 (ANCHOR), the participant foveates the target orange cuboid on the tabletop. Gaze then shifts away across the tabletop at fixation 57 and moves to the central target object at fixation 58 (GRASP), at which point the left hand reaches out and grasps the remembered orange cuboid. At fixation 59 (LIFT), the left hand lifts the cuboid while gaze remains directed elsewhere on the tabletop.*

Figure 14 illustrates a representative sequence from a static turntable trial (Subject 81, Trial 7; 0 RPM). In this example, the participant foveates a target cuboid on the tabletop, shifts gaze away for 3 intervening fixations to attend to other regions of the workspace, and subsequently grasps the remembered cuboid without re-fixating it immediately prior to contact. Observing this behavior even in the static 0 RPM condition – where the resource pile does not move – demonstrates that participants routinely buffer and maintain short-term spatial representations across multiple gaze shifts rather than acquiring block locations strictly at the moment of grasp.

A repeated measures ANOVA yielded no significant main effect of Trial for any of the primary oculomotor metrics (all $F(7, 623) < 2.0$, $p > .05$).

Figure 15 shows fixation duration (ms) across Trials 1–8 for Free and Restricted mobility, relative to an absolute mean of 279.03 ms. Free mobility is higher than Restricted in every trial, starting below the mean in Trials 1–2 (~275–276 ms) before remaining above it and peaking in Trial 8 (~294 ms). Restricted mobility stays below the mean throughout, rising from ~253 ms (Trial 1) to ~279 ms (Trial 6) before dipping slightly. Error bars overlap at every trial, signifying that mobility does not have any significant effect on fixation durations. However, while not statistically significant, an increasing trend of fixation durations as the trials progressed is noticeable, i.e., Free: 275 ms (trial 1) vs 292 ms (trial 8) and Restricted: 253 ms (trial 1) vs 272 ms (trial 8).

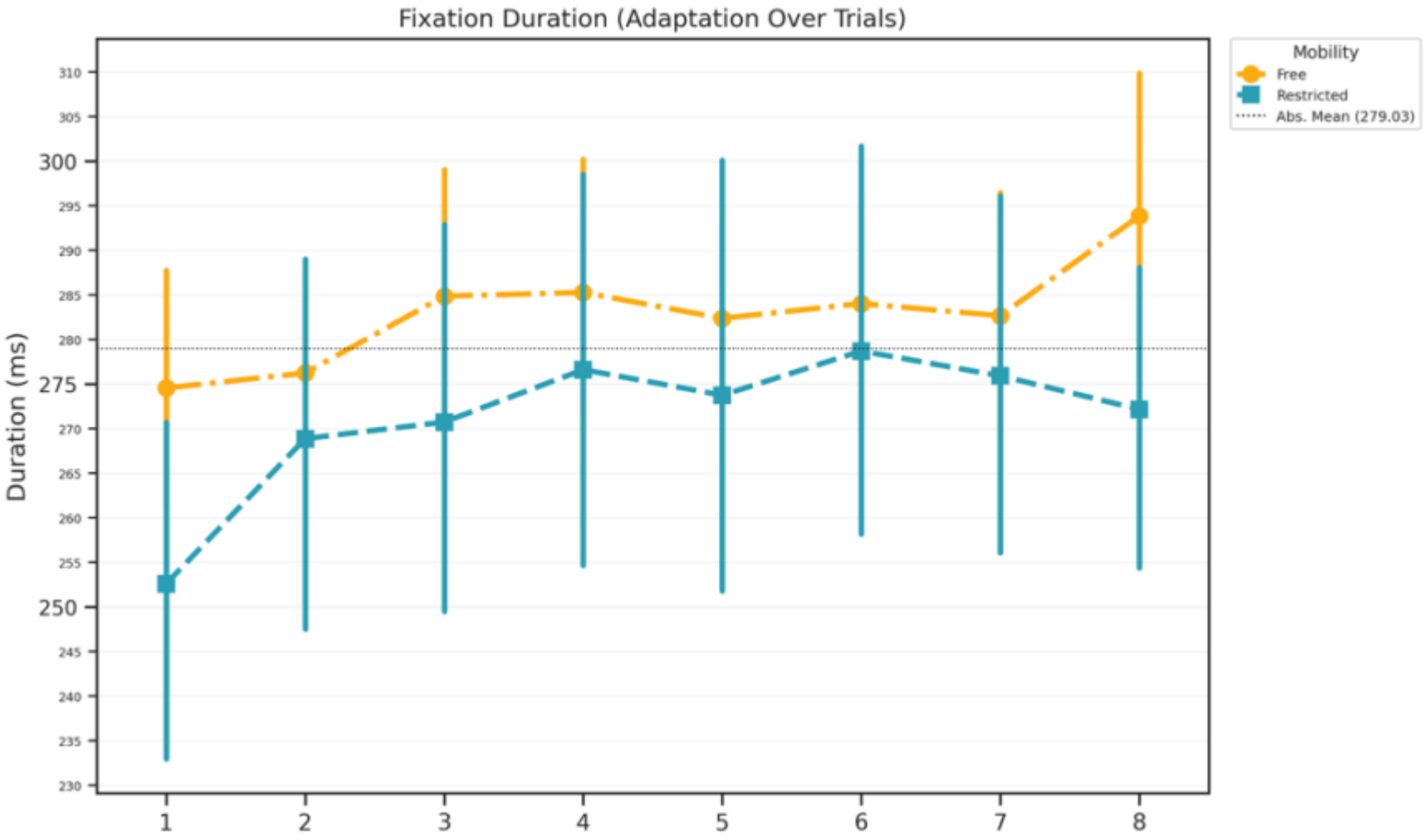

*Figure 15 Fixation duration (ms) as a function of Trial Number (x-axis) and Subject Mobility (color/line style), pooled across Stimuli Difficulty and Turntable Rotation Speed. The dotted line indicates the grand mean (279.03 ms).*

Figure 16 shows saccade amplitude (in degrees) across Trials 1 through 8 for Free and Restricted mobility, relative to an absolute mean of 12.49°. Free mobility begins near the absolute mean in Trial 1 (~12.4°) and remains above it from Trial 2 onward, fluctuating between ~12.7° (Trial 3) and ~13.8° (Trial 7). Restricted mobility stays below the absolute mean across all trials, ranging from ~10.8° (Trial 5) to ~11.7° (Trial 8). Neither trajectory shows a steady monotonic trend, and the two conditions remain largely separated across trials.

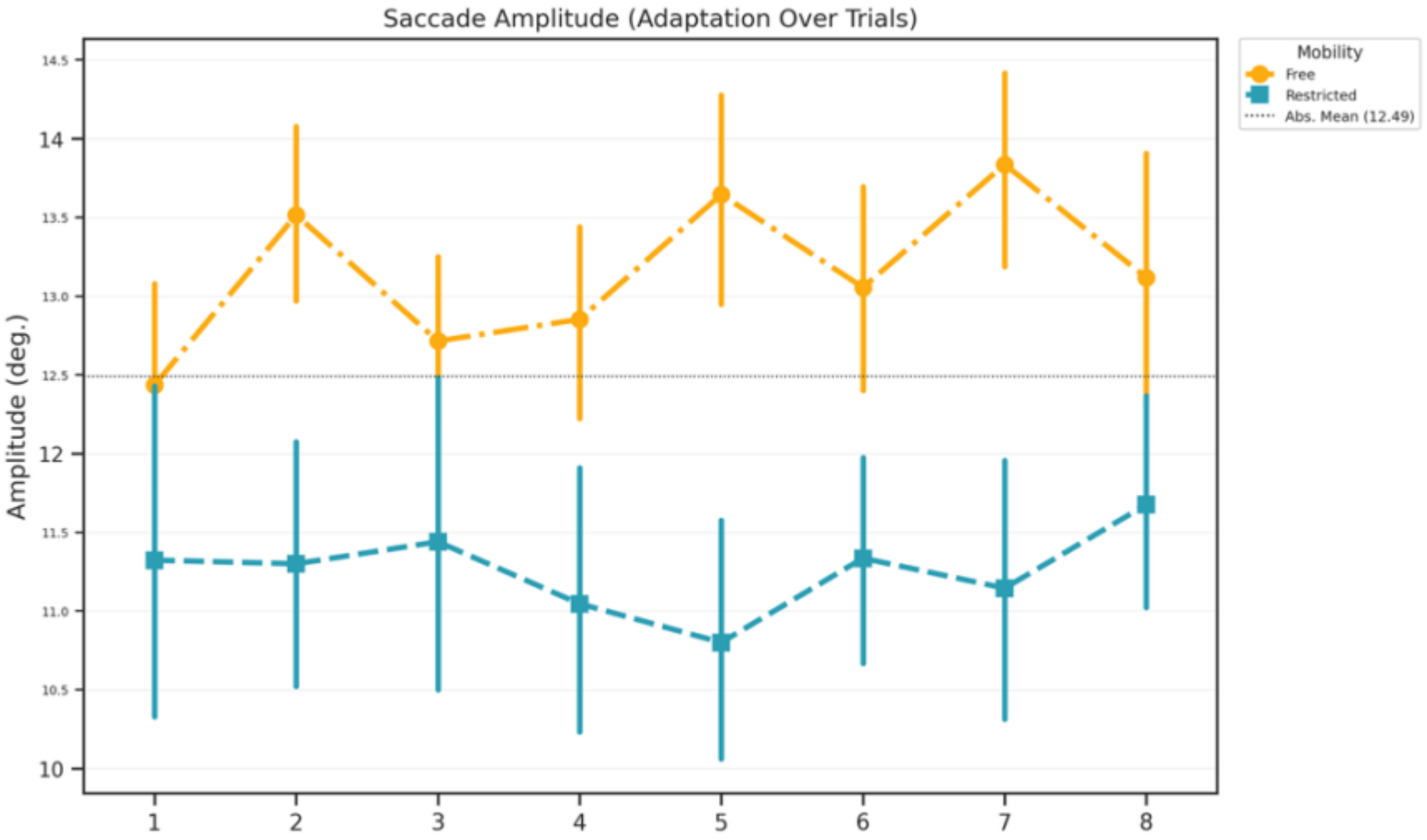

*Figure 16 Saccade amplitude (deg.) as a function of Trial Number (x-axis) and Subject Mobility (color/line style), pooled across Stimuli Difficulty and Turntable Rotation Speed. The dotted line indicates the grand mean (12.49°).*

## Kinematic Results

The kinematic analysis characterizes the physical engagement of the participants, examining how head pose and hand tracking were coordinated in solving this task.

Head movement served as the primary mechanism for spatial coupling with the rotating stimuli. We observed a massive main effect of Rotation Speed on both Head Translation ($F(3, 267) = 145.2$, $p < .001$) and Head Orientation ($F(3, 267) = 162.8$, $p < .001$).

As illustrated in Figure 17 (we see the same pattern for translation as well), physical movement scaled almost linearly with the object's velocity. In the "Hard" condition at 15 RPM, participants translated their heads an average of nearly 25 meters (cumulative path length) and rotated over huge angular distances to keep the target in view (absolute mean of 12,832.84°). Both conditions increase markedly with difficulty, and Restricted values are consistently higher than Free with non-overlapping error bars. In Easy, Restricted is ~6,300° while Free is ~4,800°. In Medium, Free (~10,900°) sits below the absolute mean and Restricted (~18,500°) above it. In Hard, Free reaches ~16,100°, while Restricted reaches ~29,300° (with error bars spanning roughly ~23,900°–34,700°).

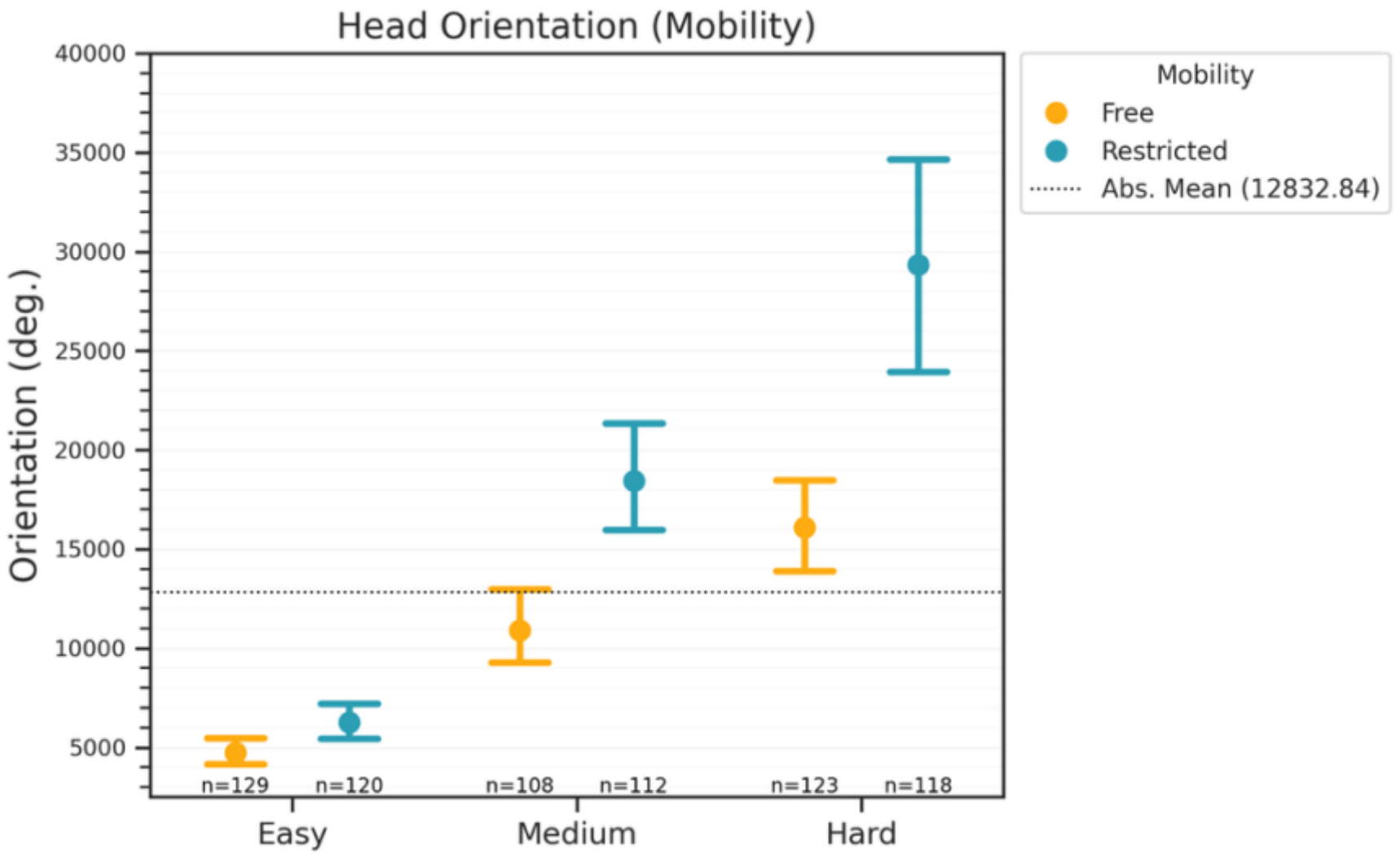

*Figure 17 Cumulative head orientation (deg.) as a function of Stimuli Difficulty (x-axis) and Subject Mobility (color), pooled across Turntable Rotation Speed and Trial Number. The dotted line indicates the grand mean (12,832.84°).*

Analysis of hand movement reveals a distinct compensatory mechanism. Like head movement, Hand Translation was strongly influenced by Rotation Speed ($F(3, 267) = 104.9$, $p < .001$) with an absolute mean of 26.05 m. Figure 18 shows that movement increases with both difficulty and speed, alongside widening error bars. In Easy, all speeds stay below the mean (~10.1–16.5 m). In Medium, values rise from ~16.6 m (0 RPM) to ~41.2 m (15 RPM). In Hard, all speeds exceed the mean (~27.3 m to ~62 m).

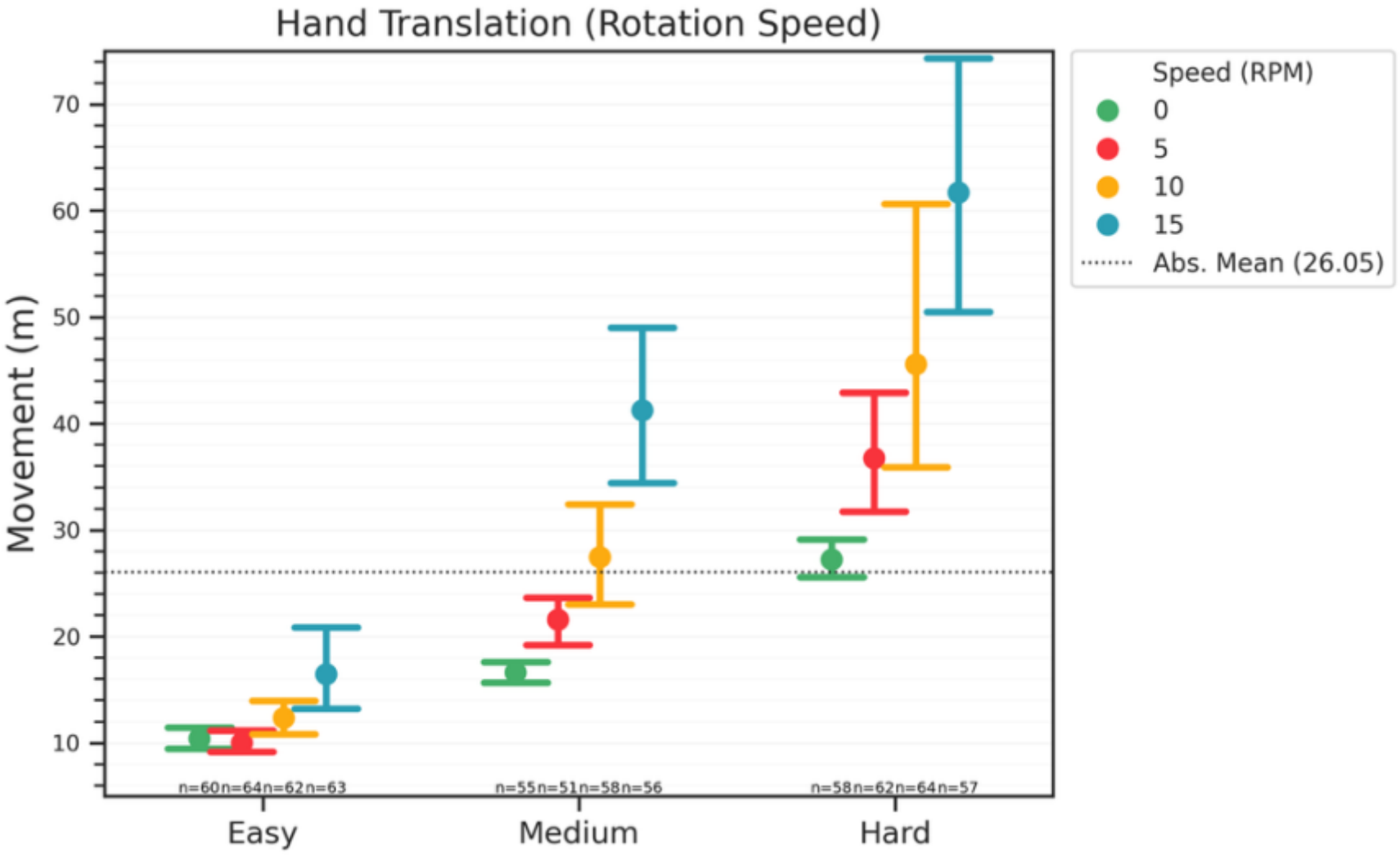

*Figure 18 Hand translation (m) as a function of Stimuli Difficulty (x-axis) and Turntable Rotation Speed (color), pooled across Subject Mobility and Trial Number. The dotted line indicates the grand mean (26.05 m).*

In contrast to head translation, Mobility had no significant effect on hand translation ($F(1, 89) = 1.4$, $p = .23$). Even though the Restricted condition eliminated walking around the turntable, participants' hands still covered roughly the same cumulative distance across all difficulty levels as they did when moving freely.

Figure 19 shows hand translation (in meters) across Easy, Medium, and Hard difficulties for Free and Restricted mobility, relative to an absolute mean of 26.05 m. Movement increases substantially with difficulty in both conditions, accompanied by widening error bars. In Easy, both Free (~12.8 m) and Restricted (~11.2 m) remain well below the absolute mean. In Medium, Free (~27.2 m) sits slightly above the mean and Restricted (~24.9 m) slightly below it. In Hard, both exceed the mean, with Restricted (~41.4 m) slightly above Free (~40.2 m). Error bars overlap between conditions at every level.

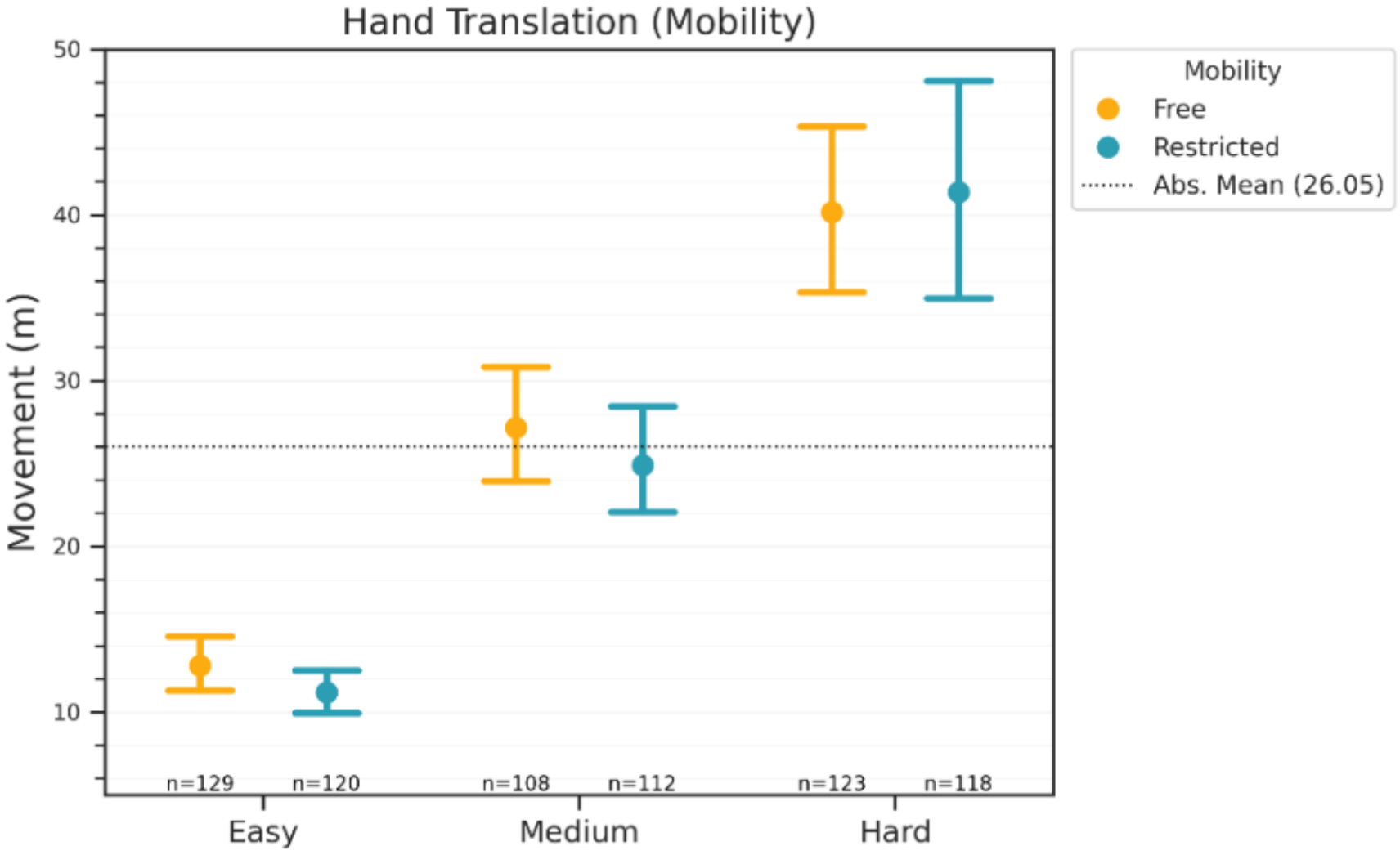

*Figure 19 Hand translation (m) as a function of Stimuli Difficulty (x-axis) and Subject Mobility (color), pooled across Turntable Rotation Speed and Trial Number. The dotted line indicates the grand mean (26.05 m).*

Finally, we assessed whether participants optimized their physical movements over the duration of the experiment to become more efficient. Consistent with the Performance and Oculomotor results, there were no significant main effects of Trial for Head Translation ($p = .65$), Head Orientation ($p = .58$), or Hand Translation ($p = .42$).

Figure 20 shows head translation (in meters) across Trials 1 through 8 for Free and Restricted mobility, relative to an absolute mean of 16.68 m. Free mobility stays higher than Restricted across all trials, remaining above the absolute mean except in Trial 5 (~15.3 m) and peaking in Trial 3 (~22.3 m). Restricted mobility stays below the absolute mean throughout, ranging from ~10.1 m (Trial 6) to ~15.0 m (Trial 4). Neither trajectory shows a monotonic trend, and error bars overlap in several trials (e.g., Trials 2, 4, and 5).

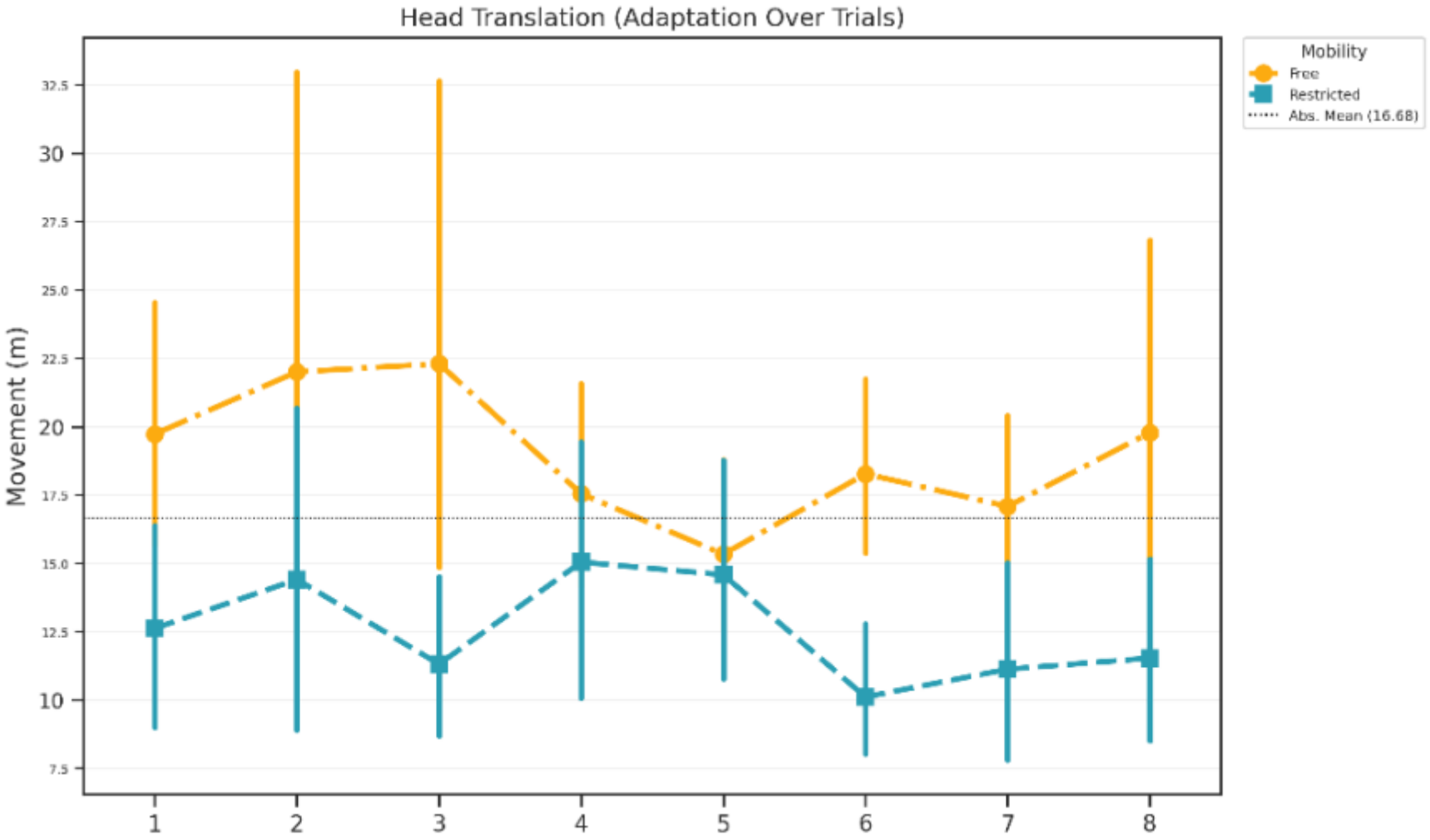

*Figure 20 Head translation (m) as a function of Trial Number (x-axis) and Subject Mobility (color/line style), pooled across Stimuli Difficulty and Turntable Rotation Speed. The dotted line indicates the grand mean (16.68 m).*

Figure 21 shows head orientation (in degrees) across Trials 1 through 8 for Free and Restricted mobility, relative to an absolute mean of 12,832.84°. Restricted mobility remains higher than Free across all trials, staying above the absolute mean except in Trial 6 (~12,500°) and peaking in Trial 1 (~20,500°). Free mobility stays below the absolute mean throughout, ranging from ~8,900° (Trial 7) to ~12,700° (Trial 8). Neither trajectory follows a monotonic trend, and Restricted exhibits wider error bars that overlap with Free in several trials.

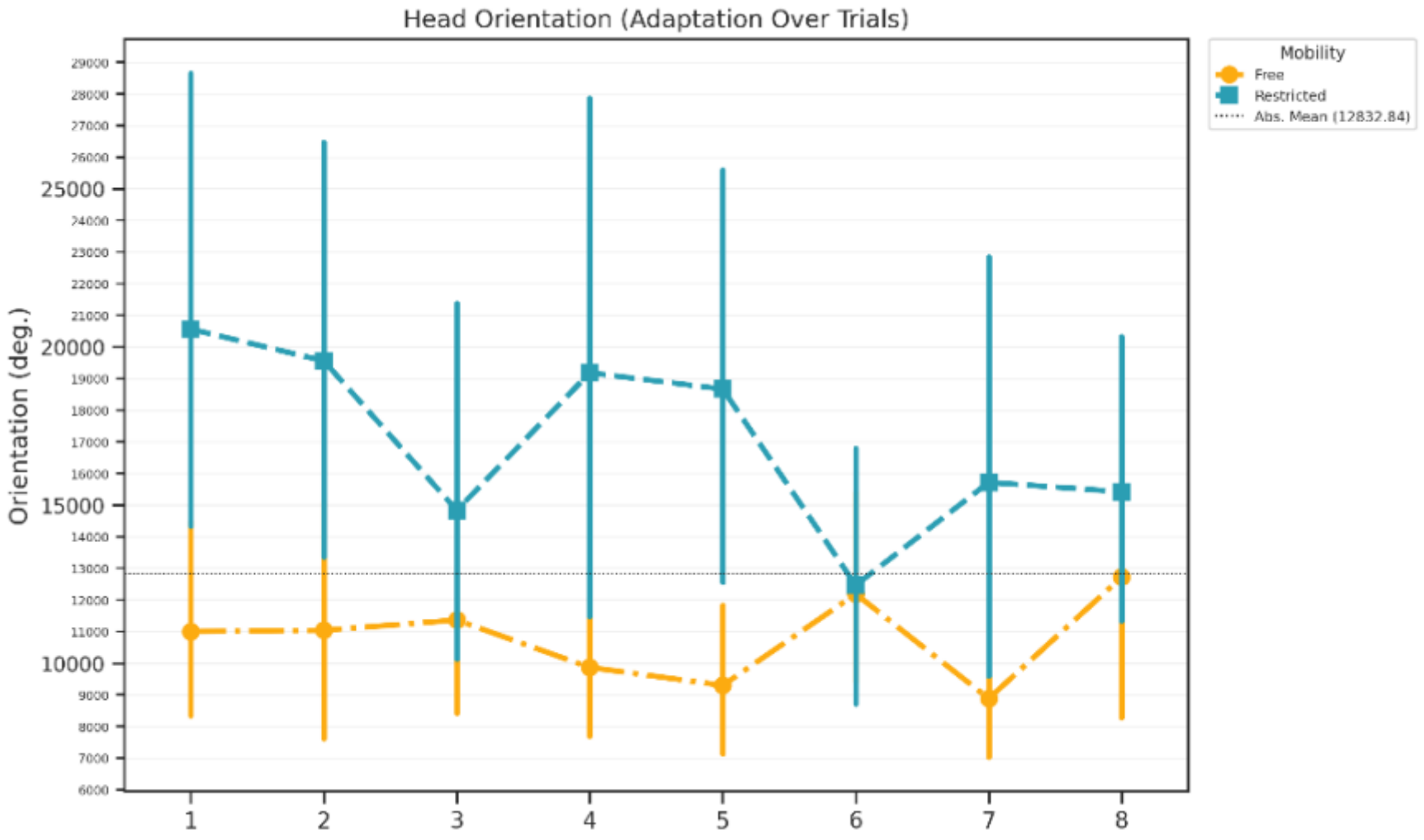

*Figure 21 Cumulative head orientation (deg.) as a function of Trial Number (x-axis) and Subject Mobility (color/line style), pooled across Stimuli Difficulty and Turntable Rotation Speed. The dotted line indicates the grand mean (12,832.84°).*

Lastly, Figure 22 shows hand translation (in meters) across Trials 1 through 8 for Free and Restricted mobility, relative to an absolute mean of 26.05 m. Both conditions fluctuate around the absolute mean without a monotonic trend, crossing multiple times. Free ranges from ~22.6 m (Trial 5) to ~30.0 m (Trial 3), while Restricted ranges from ~19.8 m (Trial 6) to ~31.3 m (Trial 4). Restricted is higher in Trials 2, 4, and 5, and Free is higher otherwise. Error bars overlap substantially at every trial.

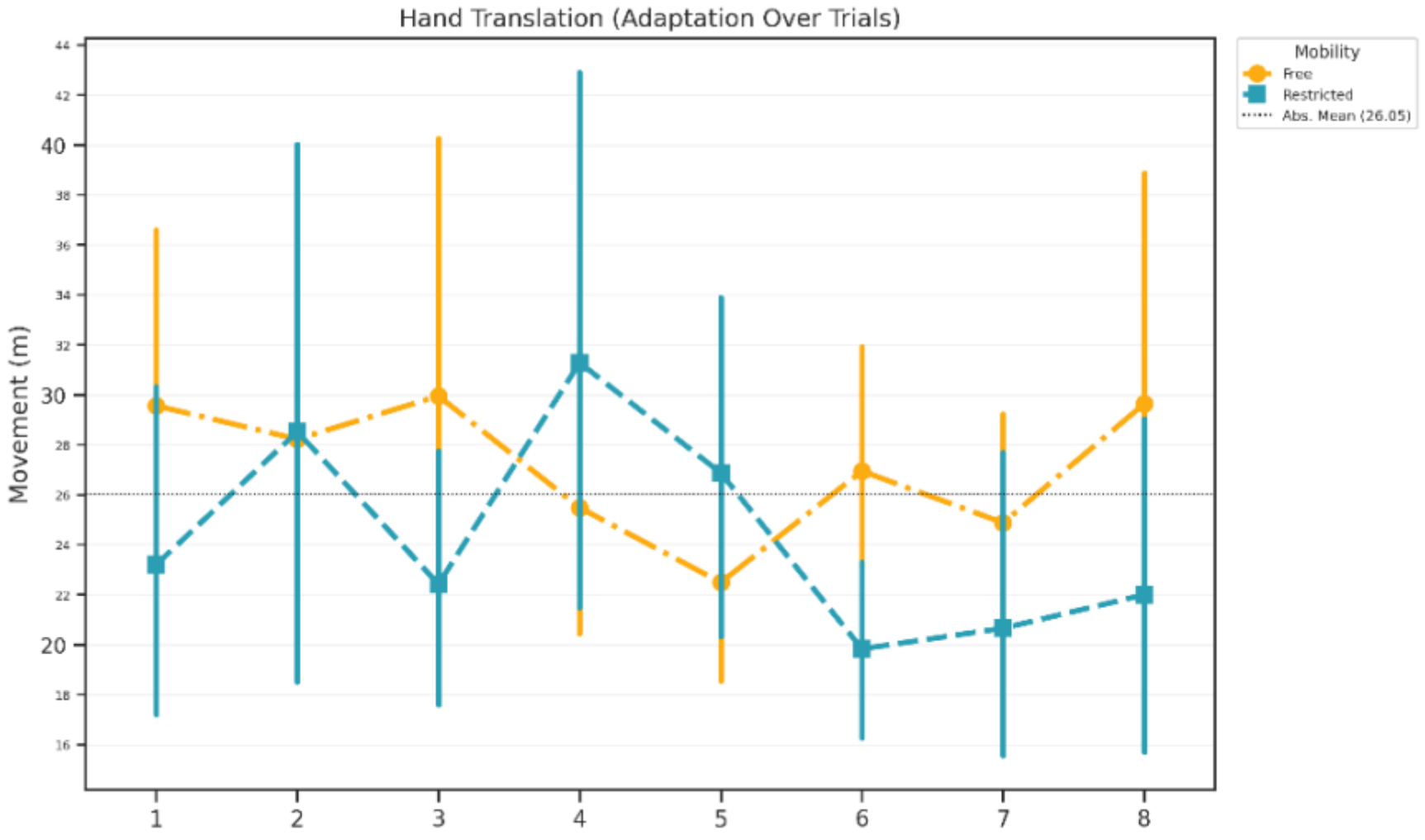

*Figure 22 Hand translation (m) as a function of Trial Number (x-axis) and Subject Mobility (color/line style), pooled across Stimuli Difficulty and Turntable Rotation Speed. The dotted line indicates the grand mean (26.05 m).*

## Discussion

This study revisited the classic block-copying paradigm pioneered by Ballard, Hayhoe, and colleagues (Ballard et al., 1992, 1995; Pelz et al., 2001) by transitioning it from a seated, planar workspace into a fully three-dimensional, navigable, and dynamic physical environment. By recording gaze, head pose, and bimanual kinematics across 90 untethered participants completing 720 trials, we quantified how human visuomotor problem-solving scales with 3D geometric complexity, continuous environmental motion, and physical mobility constraints. Overall, our findings confirm several foundational principles of active vision, such as the task-dependent coupling of eye, head, and hand and the stability of fixation dwell times, while challenging the generality of others and revealing compensatory mechanisms that only emerge when observers actively navigate and manipulate a dynamic 3D world. To connect our empirical findings directly to the eight extensions and hypotheses previewed in the Introduction, Table 2 summarizes how each point relates to the classic Ballard-Blocks baseline and our results. Following the table, the points are discussed in more detail.

*Table 2 Synthesis of how the present 3D block-copying results confirm, extend, or challenge the eight points previewed in the Introduction relative to Ballard-Blocks (Ballard et al., 1992, 1995; Pelz et al., 2001).*

| Point | Ballard-Blocks Baseline | Present 3D Study Evidence | Relationship |
| --- | --- | --- | --- |
| **1** | Seated observer facing a monitor or flat board; gaze shifts suffice | Full 3D navigable workspace; trajectories span up to 58.1 m head and 116.3 m hand travel (Fig. 6) | Extends |
| **2** | Planar 2D block patterns with no occluded "back side" | 3D cuboids (4 to 12 blocks); restricting mobility impairs Hard accuracy (~75% vs. ~83% Free; Fig. 7) | Extends & Challenges |
| **3** | Tethered/seated stance; single-finger tracking | Free vs. Restricted stance + bimanual tracking; hand translation decouples from body mobility ($p = .23$; Fig. 19) | Extends |
| **4** | Small cohorts <=10 subjects, up to 26 trials each) | 90 subjects, 720 trials, 150,579 labeled fixations, 5,814 pickups; robust factorial ANOVAs across 21 conditions | Extends |
| **5** | Fixations confined to model, resource pile, and workspace | 37.31% of all fixations land on empty tabletop (28.21%) or off-table space (9.10%) (Table 1) | New Behavior |
| **6** | Similar per-block fixation durations across subjects (Ballard et al., 1995, Fig. 7) | Fixation dwell times remain tightly clustered (~260 to 280 ms; grand mean 279.03 ms; Figs. 10 and 11) | Confirms |
| **7** | "Just-in-time" gaze lookup; minimal spatial memory | Rotating scenes double fixation counts (~200 to ~400; Fig. 9); 40.7% median delayed memory-guided pickups across every participant, including at 0 RPM (Fig. 14) | Extends & Challenges |
| **8** | Pro-active/predictive gaze shaped by learned dynamics | Immediate recruitment (no Trial effect, all $p > .05$; Figs. 8, 15, 16, and 20 to 22) interleaving 3D comparison and dynamic visual search | Extends & Challenges |

### *From Planar Workspaces to Full-3D Embodied Viewpoint Control (Points 1, 2, and 3)*

The primary motivation for this study was to move block-copying out of a seated, planar workspace into a full 3D environment where untethered observers use both hands to inspect and assemble three-dimensional structures (Points 1 to 3). Even qualitatively, the 3D trajectories in Figure 6 illustrate how profoundly this changes the task: whether navigating around a stationary 3D model at 0 RPM (8.37 m head travel, 37.52 m hand travel) or tracking a rapidly rotating workspace at 15 RPM (58.12 m head travel, 116.29 m hand travel), participants rely on continuous whole-body and bimanual coordination that has no counterpart in seated 2D block-copying.

Unlike planar block patterns where eye movements alone suffice, our 3D target configurations possess a "back side" and self-occlusions that make 3D viewpoint change essential (Point 2). The significant interaction between Mobility and Difficulty on accuracy ($F(2, 178) = 8.9$, $p = 13$; Figure 7) directly quantifies this embodied requirement. In Easy trials (4 cuboids), where self-occlusion is least, restricting mobility actually improved accuracy (~88% vs. ~81% for Free), suggesting that a fixed stance simplifies visuomotor control by reducing the degrees of freedom that must be coordinated. In Hard trials (12 cuboids), however, this advantage reversed sharply: restricting mobility significantly degraded accuracy (~75% vs. ~83% for Free). For complex 3D structures, physically navigating the workspace to resolve occlusions and generate motion parallax is not merely convenient; it is critical for accurate spatial reasoning.

Comparing Free and Restricted mobility while tracking both hands (Point 3) further reveals how the sensorimotor system reorganizes when whole-body navigation is blocked. Under Free conditions, participants scaled head translation ($F(3, 267) = 145.2$, $p < .001$) and head orientation ($F(3, 267) = 162.8$, $p < .001$) almost linearly with turntable velocity, peaking near 25 m of head translation in Hard 15 RPM trials. When locomotion was restricted, head translation was necessarily clamped, yet participants compensated by dramatically increasing both cumulative head orientation (reaching ~29,300° in Hard trials; Figure 17) and fixation frequency ($F(1, 89) = 19.8$, $p < .001$; ~450 vs. ~310 fixations in Hard; Figure 9). Crucially, hand translation dissociated sharply from head translation: while rotation speed strongly drove hand movement ($F(3, 267) = 104.9$, $p < .001$; Figure 18), mobility restriction had no significant effect on cumulative hand travel ($F(1, 89) = 1.4$, $p = .23$; Figure 19). Pelz et al. (2001) and Ballard et al. (1995) noted that head movements exhibit flexibility and can diverge from gaze to align with hand trajectories. Our results extend this principle to full-body bimanual interaction, supported by balanced direct fixations on the right (2.64%) and left (2.27%) hands (Table 1): when whole-body movement is constrained, the motor system does not scale back manual engagement, but instead shifts the burden from locomotion to arm reaches while offloading spatial stabilization onto heightened head rotation and denser ocular sampling.

Notably, although hand translation was measured in the world frame without separate torso tracking, the absence of a Mobility effect on hand translation ($p = .23$), despite large differences in head translation between Free and Restricted trials, indicates that our hand-movement metric is not trivially confounded by whole-body locomotion.

### *Environment Fixations and the Value of Large-Scale Quantification (Points 4 and 5)*

A second major distinction from Ballard-Blocks lies in both the scale of the dataset (Point 4) and the emergence of gaze behaviors absent in 2D setups (Point 5). Whereas prior block-copying studies recorded at most 10 participants across up to 26 trials each, our dataset of 90 participants, 720 trials, 150,579 semantically labeled fixations, and 5,814 annotated tabletop pickups enables robust statistical characterization of variability and interactions across 21 experimental configurations.

This large-scale labeling directly confirms Point 5: active 3D block-copying cannot proceed without extensive fixations away from the blocks themselves. Across the full dataset (Table 1), core task structures (the Target Object at 28.18%, the Assembly Area at 24.08%, and loose Building Blocks at 3.94%) accounted for 56.20% of all fixations, while over one-third of all visual sampling (37.31%, or 56,178 fixations) landed on Other Tabletop regions (28.21%) and Off Table space (9.10%). In high-speed dynamic trials, this share rose even higher, exceeding half of all fixations (55.6%) in the representative 15 RPM Free trial (Figure 6). Consistent with our prior 3D active visual search findings (Wu & Tsotsos, 2025), these non-object fixations reflect spatial-context monitoring required to guide locomotion around the apparatus, track moving workspace geometry, and plan upcoming viewpoint changes, all of which are demands that do not exist when an observer is seated in front of a static 2D board.

### *Oculomotor Consistency and Saccadic Contraction Under Uncertainty (Point 6)*

Our oculomotor results simultaneously confirm Ballard et al.'s (1995) observation of cross-subject consistency within conditions (Point 6) and show how spatial uncertainty reshapes eye-in-head sampling scope. Although rotation speed had a statistically significant effect on fixation duration ($F(3, 267) = 8.5$, $p < .001$; Figure 11), the effect was functionally subtle, with mean durations remaining tightly clustered around 260 to 280 ms (grand mean 279.03 ms) and overlapping substantially across speeds and mobility levels (Figures 10 and 11). This aligns closely with Ballard et al. (1995, Figure 7), indicating that the visual system does not absorb higher 3D or dynamic load by prolonging individual fixations, but rather by preserving a stable dwell-time rhythm while increasing sampling frequency.

In contrast to stable fixation durations, eye-in-head saccade amplitude exhibited a clear, inverse monotonic contraction with turntable speed ($F(3, 267) = 98.2$, $p < .001$; Figure 12), dropping from ~14.5° at 0 RPM to ~10° at 15 RPM. A parallel contraction occurred when mobility was restricted ($F(1, 89) = 15.6$, $p < .001$; Figure 13), with Free mobility consistently remaining above the 12.49° grand mean (~12.7° to 13.8°) and Restricted mobility falling below it (~10.3° to 12.1°) across all difficulty levels. While this contraction aligns loosely with the general observation that uncertainty and motor cost shape gaze allocation (Tatler et al., 2011; Hayhoe, 2017), it also exposes the limits of a gaze-centric framework derived from seated, 2D tasks. Under static, unimpeded conditions, observers execute broad eye-in-head saccades linking the model, resource pile, and assembly area. As rotational velocity increases or physical mobility is removed, spatial uncertainty rises, and large eye-in-head shifts become costlier to coordinate against a moving background. The oculomotor system consequently shifts toward localized, shorter saccades (a form of functional visual tunneling), while offloading larger angular displacements onto head rotation and whole-body movement that seated setups cannot capture. A statistical decision-making framework would only predict this redistribution if its action space and cost function were expanded beyond eye-centric gaze selection to jointly specify the biomechanical costs of head rotation, whole-body locomotion, and 3D self-occlusion. Without those coupled 3D constraints, gaze-centric decision models remain under-determined and cannot by themselves predict whether observers will shorten ocular saccades and offload coverage to the head and body or instead execute larger predictive eye movements.

### *Limits of "Just-in-Time" Gaze and Task-Driven Interleaving (Points 7 and 8)*

Finally, our findings bear directly on Hayhoe and Ballard's (2005) two central theoretical principles: the "just-in-time" gaze strategy (Point 7) and pro-active, predictive gaze (Point 8). In static, planar block-copying, resource blocks remain at fixed coordinates, allowing observers to treat the physical world as an external memory store (O'Regan, 1992) and defer visual acquisition until the exact moment a motor sub-task requires it. Two converging lines of evidence in our data challenge "just-in-time" lookup as a universal principle of natural vision. First, when the workspace rotates, the spatial coordinates of both the target model and scattered building blocks continuously expire. Participants managed this temporal decay by aggressively increasing their sampling rate, nearly doubling fixation counts in Hard trials from 0 to 15 RPM (~200 vs. ~400; $F(3, 267) = 132.4$, $p < .001$) at a substantial cost to response time ($F(3, 267) = 115.6$, $p < .001$) and response-time variance. Second, and even more directly, our pickup analysis revealed that across 5,814 tabletop pickups, 2,367 were delayed memory-guided pickups (median 40.7%, range 10.17% to 42.86%), with every participant exhibiting this behavior. As illustrated in Figure 14 (Subject 81, Trial 7), participants frequently foveated a target cuboid, shifted gaze away for multiple intervening fixations, and then accurately grasped the remembered block without re-fixating it immediately before contact, even in static 0 RPM trials. Rather than acquiring spatial locations strictly at the moment of grasp, observers routinely buffer and maintain short-term spatial representations across multiple gaze shifts. In other words, memory-guided grasp behaviors were significant elements during block-copying action.

With respect to Point 8, it is important to specify what constitutes predictive evidence in the present dataset. Because fine-grained eye, head, and hand arrival latencies are reserved for future temporal analysis, our current evidence for prediction is behavioral and kinematic rather than based on saccade-lead latency. Sustaining high assembly accuracy (~85% overall) on a continuously rotating turntable up to 15 RPM requires anticipating future spatial states rather than reacting solely to static snapshots: participants must intercept moving cuboids and place them onto a moving assembly mat (Figures 6 and 18), scale head and whole-body trajectories with turntable velocity to preserve viable viewpoints (Figure 17), and direct substantial visual sampling to empty tabletop and off-table space (37.31% overall; 55.6% at 15 RPM in Figure 6) to coordinate locomotion and interception. In classic accounts such as cricket batting (Land & McLeod, 2000; Hayhoe & Ballard, 2005), proactive gaze is framed primarily as a low-level, single-event oculomotor anticipation. In dynamic 3D block-copying, however, observers must maintain and synchronize predictions across multiple parallel behaviors simultaneously: tracking the rotating assembly area, anticipating the positions of loose blocks, planning upcoming viewpoints to resolve 3D self-occlusion, and coordinating bimanual reaches. Maintaining predictions across these concurrent demands pushes prediction higher up in the visuomotor hierarchy, from a local oculomotor mechanism to a planning-level function of an executive control system.

This executive-level coordination also ties Point 8 directly back to the memory demands identified in Point 7. Because overt gaze is inherently serial, participants cannot inspect the 3D model, search for moving building blocks, monitor the rotating assembly area, and guide locomotion at the same instant. Instead, they must serially interleave three distinct visuomotor sub-tasks: 3D model-to-copy verification (a 3D Same-Different task; Solbach & Tsotsos, 2023), active visual search for moving building blocks (Wu & Tsotsos, 2025), and whole-body viewpoint planning. Crucially, while overt execution is serial, the purpose, spatial state, and progress of each sub-task must be maintained in parallel across interruptions. Serial interleaving of parallel objectives therefore requires active short-term memory to track suspended sub-tasks and resume them accurately. Seen from this perspective, the high rate of delayed memory-guided pickups (40.7% median; Figure 14) is not an isolated exception to "just-in-time" gaze, but a direct manifestation of the spatial and task-state memory required to coordinate parallel goals in a dynamic 3D world.

### *Immediate Deployment and the Absence of Short-Term Adaptation*

Supporting the view of task-driven visuomotor algorithms (Point 8), we found no statistically significant main effect of Trial (1 through 8) across any measurement domain: accuracy ($p = .34$), response time ($p = .07$; Figure 8), oculomotor metrics (all $p > .05$; Figures 15 and 16), or kinematic measures (head translation $p = .65$, head orientation $p = .58$, hand translation $p = .42$; Figures 20 to 22). Aside from a subtle, non-significant upward drift in fixation duration across trials, performance and movement trajectories remained flat. Methodologically, this stability confirms that our reported effects of difficulty, rotation speed, and mobility reflect the experimental manipulations rather than practice or fatigue. Theoretically, it indicates that the visuomotor strategies recruited here (high-frequency visual sampling, saccadic contraction, environmental context fixations, short-term spatial buffering during memory-guided pickups, whole-body tracking, and compensatory head-hand decoupling) are not short-term heuristics learned during the session, but immediately accessible sensorimotor control loops deployed as soon as 3D task demands require them.

## Limitations and Future Directions

While this study isolates the effects of 3D complexity, rotational velocity, and physical mobility under tightly controlled laboratory conditions, constant-velocity turntable rotation represents a predictable form of environmental dynamics. Naturalistic settings frequently involve irregular perturbations and self-paced object motion that may place different demands on predictive gaze and bimanual coordination. Our dataset does not include these. Future analyses of our dataset might examine fine-grained temporal sequences, specifically the relative arrival latencies of eyes, head, and both hands during pickup and placement events, to test how the eye, head, and hand synergies identified by Pelz et al. (2001) operate when both hands and full-body navigation are engaged in 3D space.

## Conclusion

By extending the classic block-copying paradigm into a three-dimensional, navigable, and dynamic workspace, this study characterizes the breadth of visuomotor behaviors required for real-world spatial problem-solving. Across 90 untethered participants, 720 trials, 150,579 labeled fixations, and 5,814 tabletop pickups, Table 2 summarizes how our findings map onto the eight points relative to the Ballard-Blocks baseline. While our results confirm the stability of fixation dwell times near 279 ms (Point 6) and extend earlier observations to larger cohorts, full-3D navigation, and bimanual coordination (Points 1, 3, and 4), the central contribution of this work lies in the novel behavior that emerges in 3D space and the three established assumptions that are directly challenged.

First, transitioning out of a seated planar workspace reveals a novel gaze behavior with no 2D counterpart (Point 5): active 3D assembly requires extensive spatial-context sampling, with 37.31% of all fixations directed to empty tabletop (28.21%) or off-table regions (9.10%) to guide locomotion, monitor moving workspace geometry, and plan upcoming viewpoint changes. Second, our results challenge the sufficiency of gaze shifts alone for 3D spatial tasks (Point 2). Because 3D structures introduce self-occlusions, restricting whole-body mobility impairs accuracy on complex 12-cuboid configurations (~75% vs. ~83% Free), even though a fixed stance can simplify low-occlusion tasks. When navigation is blocked, the motor system preserves manual engagement by decoupling hand translation from body translation ($p = .23$), offloading spatial stabilization onto increased head rotation and higher fixation frequency.

Third, two converging findings challenge the generality of a purely "just-in-time" gaze lookup strategy (Point 7). When turntable rotation causes spatial coordinates to expire, the oculomotor system adapts not by prolonging individual fixations, but by nearly doubling fixation counts (~200 to ~400) and contracting eye-in-head saccade amplitudes. More directly, a median of 40.7% of all tabletop pickups occur memory-guided multiple fixations after initial inspection across every participant, including in static 0 RPM trials, demonstrating routine reliance on short-term spatial memory rather than strictly just-in-time foveation. Fourth, our results refine and challenge accounts of proactive gaze that emphasize session-level learning of scene dynamics (Point 8). The absence of significant trial-by-trial adaptation across performance, oculomotor, and kinematic domains (all $p > .05$) indicates that the strategies needed to interleave 3D comparison, dynamic visual search, and viewpoint planning are not short-term heuristics learned during the session, but immediately accessible visuomotor algorithms recruited as soon as task demands require them. Ultimately, revisiting block-copying in an unimpeded, dynamic 3D environment confirms that natural vision is an active, continuous process of synchronizing perception, short-term spatial memory, and bimanual action with a changing three-dimensional world.

## Acknowledgements

The authors thank Helia Ostadalipour and Tirth Ajaykumar Patel for their assistance in recording portions of the experimental data. This work was supported in part by grants from the Natural Sciences and Engineering Research Council of Canada (Grant Number RGPIN-2022-04606) and Google Canada Corp.